\ifdefined\XeTeXversion
\documentclass[]{fairmeta-purple}

\definecolor{cmarkgreen}{HTML}{00B34D}
\definecolor{SRLavender}{HTML}{F3EBF6}
\definecolor{SRPink}{HTML}{FDE8EF}
\definecolor{SRDeep}{HTML}{6A2D80}

\definecolor{xmarkred}{HTML}{FF0000}
\usepackage{fancyvrb}
\usepackage{longtable}
\usepackage{placeins}
\newcommand{\Needspace}[1]{}
\newcommand{\appmono}{\ttfamily}
\fvset{fontsize=\footnotesize, formatcom=\appmono}
\definecolor{AppBack}{HTML}{F7F5F9}
\tcbset{appfile/.style={breakable, enhanced, colback=AppBack, colframe=SRDeep, coltitle=white,
  fonttitle=\sffamily\bfseries\small, boxrule=0.5pt, arc=1.5pt, left=4pt, right=4pt, top=3pt, bottom=3pt,
  toptitle=1pt, bottomtitle=1pt, before skip=6pt, after skip=8pt}}

\newcommand{\yes}{\tikz[baseline=-0.1ex,x=1ex,y=1ex]\draw[cmarkgreen,line width=0.95pt,line cap=round,line join=round](0,0.75)--(0.38,0.3)--(1.15,1.35);}
\newcommand{\no}{\tikz[baseline=-0.1ex,x=1ex,y=1ex]\draw[xmarkred,line width=0.95pt,line cap=round](0.1,0.25)--(1,1.25)(0.1,1.25)--(1,0.25);}

\DeclareRobustCommand{\specEnvelope}{\vcenter{\hbox{\tikz[x=0.68ex,y=0.68ex,line width=.38pt]{\draw (0,0) rectangle (1.65,1);\draw (0,1)--(.825,.36)--(1.65,1);}}}}
\let\specAbstract\abstract
\else
\documentclass{article}
\usepackage{amsmath,amssymb,graphicx,array,booktabs,multirow,longtable,colortbl,fancyvrb}
\usepackage[round,authoryear]{natbib}
\usepackage{hyperref}
\definecolor{SRPink}{rgb}{0.99,0.91,0.94}
\definecolor{SRLavender}{rgb}{0.95,0.92,0.97}
\newcommand{\yes}{\ensuremath{\checkmark}}
\newcommand{\no}{\ensuremath{\times}}
\newcommand{\specEnvelope}{\text{✉}}
\newcommand{\FloatBarrier}{}
\newcommand{\Needspace}[1]{}
\def\fontspec#1[#2]{}
\def\specBoxTitle appfile, title=#1\relax{\textbf{#1}\par}
\newenvironment{tcolorbox}[1][]{\par\specBoxTitle#1\relax}{\par}
\let\standardAuthor\author
\renewcommand{\author}[2][]{\standardAuthor{#2\textsuperscript{\ensuremath{#1}}}}
\newcommand{\specAbstract}[1]{\def\abstractText{#1}}
\newcommand{\email}[1]{\href{mailto:#1}{\texttt{#1}}}
\newcommand{\correspondence}[1]{\def\contactText{#1}}
\newcommand{\contributionlist}{}
\makeatletter
\newcommand{\contribution}[2][]{\g@addto@macro\contributionlist{\textsuperscript{\ensuremath{#1}}#2\quad}}
\makeatother
\fi
\title{Spec2Repo: Benchmarking Coding Agents on Software Generation from Behavioral Specifications}
\author[*\dagger]{Chuan Xiao}
\author[*\dagger]{Zhengbo Jiao}
\author[*]{Yiming Cheng}
\author[*]{Juanxi Tian}
\author[*]{Weiwei Xu}
\author[*]{Bingxiang He}
\author{Hongyu Xian}
\author{Zhikang Chen}
\author{Chenhang Cui}
\author{Rui Huang}
\author{Jiadong Hou}
\author{Zhiqian Li}
\author{Junming Liu}
\author{Tailai Chen}
\author{Yuxin Tang}
\author{Yanghao Zhou}
\author{Jiahao Ni}
\author{Yangfu Li}
\author{Yanhan Zhou}
\author{Chenyu Liu}
\author{Zijian Zhou}
\author{Kaijie Zhang}
\author{Weidong Tang}
\author{Xin Yan}
\author{Qinglong Wang}
\author{Tianle Pu}
\author{Lingxiao Jing}
\author{Bofan Zhu}
\author{Zifan Zhang}
\author{Tianyi Jiang}
\author{Baojie Wang}
\author{Haizhao Fan}
\author{Fushun Cui}
\author{Qinlei Xie}
\author{De Hua}
\author{Chenxu Zhang}
\author{Jianghan Shen}
\author{Haitian Li}
\author{Mingyu Luo}
\author{Shanyu Rong}
\author[\ddagger]{Wanhua Li}
\author[\ddagger]{Zhijiang Guo}
\author[\ddagger]{Mouxiang Chen}
\author[\ddagger]{Qi Wang}
\author[\ddagger]{Jingyuan Zhang}
\author[\ddagger]{Wei Wang}
\author[\specEnvelope]{Bing Zhao}

\contribution[*]{Core Contributors}
\contribution[\dagger]{Project Leads}
\contribution[\ddagger]{Senior Advisors}
\contribution[\specEnvelope]{Corresponding Author}

\specAbstract{%
Coding agents are increasingly expected to build software from scratch, working from a natural language description of the program and making every design decision themselves. A benchmark in this setting should leave the design to the agent and use unit tests to check the correctness of the code. Existing benchmarks for code generation at the repository level include the module layout or the function signature and types in the input document, or check the correctness of a submission against a reference solution. We introduce Spec2Repo to evaluate the ability of language models to generate code for a software repository across 150 tasks in five programming languages from a behavioral specification and an empty workspace. The test suite contains a total of 16,597 test cases to verify the correctness of a submission through the declared public interface alone, checking requirements individually and across components. Grouping the test cases into the 1,962 capabilities in the dataset, we measure model performance on the benchmark using the functional completion rate (FCR), the fraction of capabilities that pass all test cases. A large-scale evaluation of six frontier language models on Spec2Repo tests each model under two agent scaffolds. The best-performing model is able to solve 73.2\% of the capabilities in the dataset and resolves only 8.7\% of the problems. Our results show that models miss only one or two behaviors of a capability at the hand-offs between components, where in most cases the code for the requirement exists in the submission but is wrong. Agents check the correctness of the generated code using unit tests written from the same reading of the specification as the implementation, so they stop once they pass the unit tests and not when the generated code is~correct.}

\correspondence{\email{frostlin2005@gmail.com}, \email{xiongdao@alibaba-inc.com}}
\ifdefined\XeTeXversion
\metadata[Project Page]{\href{https://openenvision.github.io/Spec2Repo/}{\texttt{https://openenvision.github.io/Spec2Repo}}}
\fi

\begin{document}
\let\firstpagecontributions\contributionlist
\let\contributionlist\empty
\maketitle
\begingroup
  \makeatletter
  \renewcommand{\@makefntext}[1]{\noindent#1}
  \makeatother
  \footnotetext[0]{\raggedright\small\normalfont
    \mbox{\textsuperscript{1}\,AIDATA, Alibaba Group
      \quad\textsuperscript{2}\,Qwen, Alibaba Token Hub
      \quad\textsuperscript{3}\,DAMO Academy, Alibaba Group}\\[2pt]
    \firstpagecontributions%
  }
\endgroup
\ifdefined\XeTeXversion\else
\par\textbf{Correspondence:} \contactText
\begin{abstract}\abstractText\end{abstract}
\fi

\begin{figure}[t]
\centering
\includegraphics[width=\linewidth]{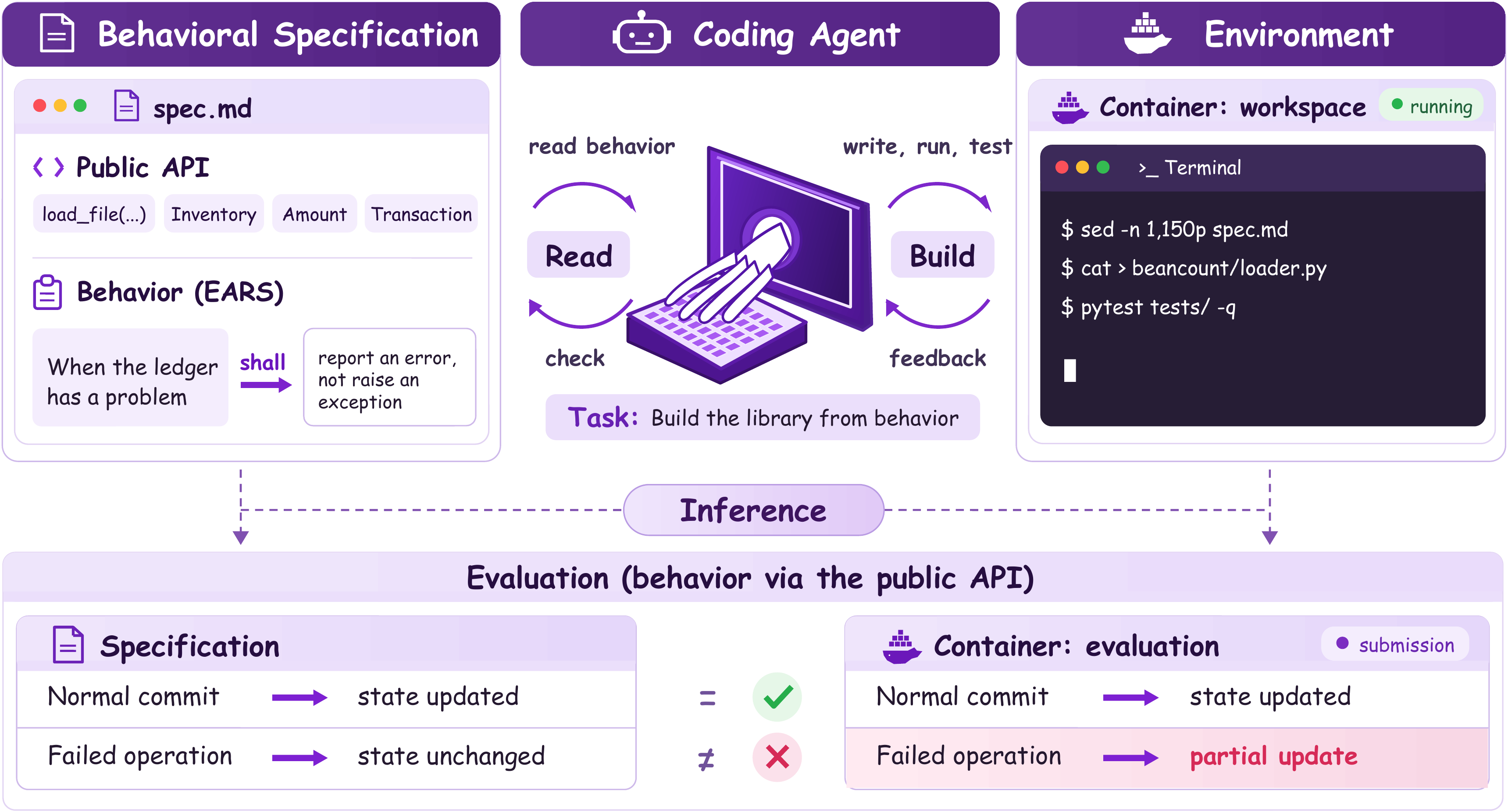}
\caption{\textbf{Spec2Repo grades a repository only by what its user-facing specification states.} \emph{Inference.} The agent receives only a behavioral specification, which declares the public API and states each required behavior the way a user would, as an EARS requirement that under a given condition the library \emph{shall} give a given response. It builds the library in a workspace container, choosing every internal design decision itself. \emph{Evaluation.} The submission is run in a separate container and checked through the public API alone, behavior by behavior against the specification, so implementations with different internal designs are graded~alike.}
\label{fig:motivation}
\end{figure}

\section{Introduction}
\label{sec:introduction}

\looseness=-1
Beyond modifying existing code, coding agents are increasingly expected to build software from scratch~\citep{yang2024sweagent,wang2025openhands,anthropic2025claudecode,openai2025codex}.
Their evaluation has grown in scope in the same way, from self-contained functions checked by unit tests~\citep{chen2021humaneval,austin2021mbpp}, to issues resolved in open-source projects~\citep{jimenez2024swebench}, and most recently to the task of generating complete repositories~\citep{zhao2024commit0,ding2025nl2repo,chen2026beyondswe,yang2026programbench}.
Building a repository from scratch requires an agent to turn a natural language description of what a system must do into a working project while making every design decision on its own.
Evaluating the ability of language models to solve this task has become an important problem for the~field.

Prior work on evaluating code generation models on this task falls into two broad categories of benchmarks.
In the first category, Commit0~\citep{zhao2024commit0}, NL2Repo-Bench~\citep{ding2025nl2repo}, the Doc2Repo track of BeyondSWE~\citep{chen2026beyondswe}, and Zero2Repo~\citep{yang2026zero2repo} evaluate the ability of language models to generate code for a complete repository from a natural language description.
In these datasets, however, the input document includes the module layout or the function signature and types for the unit tests in the test suite, so much of the internal design is fixed by the input.
This setup does not match vibe coding in practice and cannot evaluate the ability of models to build software from scratch.
The second category leaves the internal design open, while defining the desired behavior of the software from a reference solution.
ProgramBench~\citep{yang2026programbench}, RepoZero~\citep{zhang2026repozero}, and ICAE-Bench~\citep{peng2026icaebench} check the correctness of a submission against the behavior of the target reference program, so the task is to reproduce an existing program.
In E2E-SWE~\citep{ding2026e2eswe}, tasks ask agents to reimplement public standards, so model performance on the task depends on how much of those standards appeared in the pre-training data.
Both categories of benchmarks thus rely on a reference solution in the dataset, and in real-world vibe coding the user requirements come first before any implementation exists.
To address this challenge, we need to check the correctness of the generated code against its requirements alone when those requirements allow many valid designs.
Test cases that depend on the internal structure of the reference solution do not pass when a valid program uses a different design, and evaluating the quality of the generated code without unit tests is less precise and~reproducible.

We introduce \textbf{Spec2Repo}, a new benchmark dataset for code generation that meets this challenge by letting the specification alone define the desired behavior of the software.
All test cases in the benchmark check only the public behavior in the problem description, so an agent can pass the test cases without any internal design being disclosed in the input.
For each problem in the dataset, the model receives only a natural language description of the program and an empty workspace.
The specification reads like user documentation from the perspective of an external user to specify the desired behavior of the target program.
It specifies the public interface, error semantics, and invariants of the software as EARS-style requirements~\citep{mavin2009ears} without depending on the internal structure of the code.
To build high-quality test cases for each problem, we construct a set of test cases using a five-stage pipeline that rewrites upstream unit tests to call only the declared public interface.
Test cases generated from the reference solution are retained only when their expectations follow from a stated requirement.
Static checks and human review then verify the correctness of the mapping from each test case to the requirement it checks.
We also run unit tests to verify that the reference solution passes all test cases, confirming that they are satisfiable, and that an interface-only stub fails all test cases, confirming that passing them requires the specified behavior.
For well-known open-source projects, the specification departs from upstream behavior in a few places, so recalling source code from the training data does not suffice to pass the unit tests.
Spec2Repo groups the test cases in the test suite by the capabilities in the specification and measures model performance on the benchmark using the \emph{functional completion rate} (FCR), the fraction of capabilities that pass all test cases.
For example, if a transaction module passes almost all normal-commit unit tests in the test suite yet leaves partial updates after a failed operation, the generated code fails to solve the transaction capability (Figure~\ref{fig:motivation}).
The benchmark dataset contains 150 tasks in five programming languages, Python, TypeScript, Rust, Java, and Go, ranging from state machines to compilation pipelines in which multiple components in the source code share a data model.
Its test suite contains a total of 16,597 test cases grouped into 1,962 capabilities, with atomic tests of individual requirements and integration tests of workflows that span several~components.

\looseness=-1
We conduct a large-scale evaluation of six frontier language models on Spec2Repo, each under the minimal bash-only scaffold \texttt{mini-swe-agent} and a production CLI agent.
Our experimental results show that all models are far from solving the benchmark (Figure~\ref{fig:teaser}).
The best-performing model, Claude Opus 5 with \texttt{mini-swe-agent}, is able to solve 73.2\% of the capabilities in the dataset and resolves only 8.7\% of the tasks.
We observe that models implement most of each capability and miss only one or two of its behaviors, where in about half of the failed capabilities only a single test case in the test suite fails.
These failures concentrate at the hand-offs between components in the generated code.
For integration test cases in the test suite labeled with the atomic unit tests they build on, 60.0\% of failures occur when the submission passes all of those atomic test cases.
When generating code for a problem in the dataset, the model implements each function in the source code against the section of the specification that defines it and misses what other sections require of the target program.
In the vast majority of missed behaviors, the code for the requirement exists in the submission but is wrong, and the conditions left unhandled are mostly edge cases in the~input.
To understand why these errors in the generated code remain at submission, we analyze the trajectories of the models on the benchmark.
We find that models rely on passing the unit tests they wrote to decide that the problem is considered solved, even though those test cases come from the same reading of the specification as the implementation.
Their unit tests call the right public interfaces, but check the behavior of the generated code, so any requirement missed in the source code is also missing from the test cases.
Agents therefore stop once the submission passes the unit tests they wrote, convinced that the task is complete even when the generated code is not~correct.

We make three contributions.
\begin{itemize}
    \item \textbf{Benchmark.} We introduce Spec2Repo to evaluate the ability of language models to build repositories across 150 tasks in five programming languages. In each task, the specification alone defines the desired behavior of the software, and the agent receives only that specification and an empty workspace. It contains a total of 16,597 hidden test cases to check the correctness of the generated code through the declared public interface alone, and each test case maps to a stated requirement. Grouping the test cases into the 1,962 capabilities in the dataset, we define the functional completion rate (FCR), the fraction of capabilities that pass all test cases.
    \item \looseness=-1 \textbf{Construction pipeline.} We construct the benchmark using a five-stage pipeline so that no task depends on the internal structure of the reference solution. Each specification describes only the desired behavior of the software through its public interface. In this pipeline, we rewrite upstream unit tests to call only the declared public interface, and we keep test cases generated from the reference solution only when their expectations follow from a stated requirement. We verify that the reference solution passes all test cases and that an interface-only stub fails all test cases, confirming that every test case is satisfiable and non-trivial. Organizing the specification by capability allows it to depart from upstream behavior on open-source projects, so recalling source code from the training data does not suffice.
    \item \textbf{Findings.} Across twelve model and agent configurations, our experimental results show that even the best-performing model is able to solve at most 73.2\% of the capabilities in the dataset and resolves at most 8.7\% of the tasks. Undelivered capabilities miss only one or two behaviors at the hand-offs between components, where in most cases the code for the requirement exists in the submission but is wrong. Agents stop once they pass the unit tests they wrote from the same reading of the specification as the generated code, which cannot verify the correctness of requirements that reading~missed.
\end{itemize}

\section{Related Work}
\label{sec:related}

\textbf{Code generation benchmarks.}
The unit of work has grown steadily over the past few years.
Early benchmarks ask the model to generate a single function from a function signature and docstring~\citep{chen2021humaneval,austin2021mbpp} or to solve competitive programming problems~\citep{hendrycks2021apps,li2022alphacode}, and later datasets extend evaluation to classes, library-heavy code, and problem sets designed to prevent training data contamination~\citep{du2023classeval,lai2023ds1000,zhuo2025bigcodebench,jain2024livecodebench}.
Repository-level benchmarks evaluate the ability of models to generate code inside an existing codebase requiring cross-file context~\citep{liu2023repobench,ding2023crosscodeeval}.
SWE-bench~\citep{jimenez2024swebench} moved evaluation to GitHub issues from open-source projects, extended to visual and multilingual tasks~\citep{yang2024swebenchmultimodal,zan2025multiswebench} to evaluate the ability of coding agents such as SWE-agent, OpenHands, AutoCodeRover, and Agentless~\citep{yang2024sweagent,wang2025openhands,zhang2024autocoderover,xia2024agentless}.
FEA-Bench and SWE-Dev~\citep{li2025feabench,du2025swedev} task the model with adding features to an existing codebase, yet as the unit of work has grown, the internal structure of the code is still fixed in advance.
In all of these tasks, the input source code or the function signature and class skeleton fixes the design, and in Spec2Repo the agent makes every design decision below the public interface to generate a program from a~specification.

\looseness=-1
\textbf{Repository construction benchmarks.}
Project-construction benchmarks provide less scaffolding in the input to the model: Commit0~\citep{zhao2024commit0} supplies the module layout and the function signature, ProjectEval~\citep{liu2025projecteval} ranges from skeletons to natural language descriptions~\citep{ding2025nl2repo,chen2026beyondswe}, and other tasks start from specifications~\citep{luo2025rpg} or user requirements~\citep{qian2024chatdev,hong2024metagpt,li2025deveval}.
Once the internal structure of the code is not fixed, most existing benchmarks for code generation check the correctness of the generated code against a reference solution in the dataset.
NL2Repo-Bench and BeyondSWE~\citep{ding2025nl2repo,chen2026beyondswe} run the unit tests in the test set of the source project, where many test cases depend on the internal structure of the reference solution.
ICAE-Bench~\citep{peng2026icaebench} takes expected outputs from the reference solution, and ProgramBench~\citep{yang2026programbench} together with RepoZero~\citep{zhang2026repozero} checks the correctness of a submission against the behavior of the target reference program.
Zero2Repo~\citep{yang2026zero2repo} fixes the public API in an interface contract, and E2E-SWE~\citep{ding2026e2eswe} tasks reimplement public standards using unit tests to verify the correctness of the code against a reference repository.
Others evaluate the quality of the generated code without unit tests using LLM judges~\citep{starace2025paperbench,fu2026prdbench}, and test-based benchmarks report the percentage of test cases that pass.
Spec2Repo instead lets the specification alone define the desired behavior of the software.
To check the correctness of the generated code, unit tests access the submission only through the declared public interface and credit a capability only when the submission passes all test cases~(Appendix~\ref{app:comparison}).

\looseness=-1
\textbf{Specifications as test oracles.}
Information hiding~\citep{parnas1972criteria} paired with design by contract~\citep{meyer1992applying} and behavioral subtyping~\citep{liskov1994behavioral} separates the desired behavior of the target program from its implementation, and black-box testing uses the specification alone to construct a set of test cases~\citep{myers2011art}.
The test oracle problem of determining the correct output for a given input~\citep{weyuker1982testing,barr2015oracle} has resurfaced with large language models.
Recent methods use pre-trained language models to translate natural language descriptions into postconditions~\citep{endres2024nl2postcond} and GitHub issues into reproduction unit tests~\citep{mundler2024swtbench}, yet the generated test cases often check the behavior of the code, including its bugs~\citep{konstantinou2024oracles,bodicoat2026oracle}.
In existing benchmarks for code generation, the test cases in the test suite can drift from the specification in both directions.
First, some test suites are too weak and fail to reject incorrect solutions on function-level problems in the dataset~\citep{liu2023evalplus,he2025hardtests} and SWE-bench tasks~\citep{aleithan2024swebenchplus,yu2025utboost,wang2026solved}.
Second, other test suites are too strict and reject valid solutions~\citep{openai2024swebenchverified}.
The most recent audit of SWE-bench Verified~\citep{openai2026swebenchverified} finds that, among the problems in the dataset examined, 35.5\% have unit tests that enforce implementation details and 18.8\% have unit tests that check behavior not given in the problem description.
While these efforts repair unit tests after the dataset is constructed, Spec2Repo applies the black-box principle when building a set of test cases for each problem.
For each problem in our test set, we keep a test case only when its expectation follows from a stated requirement.
We also verify that the reference solution passes all test cases while an interface-only stub fails all of them, so passing the unit tests requires the specified~behavior.

\section{Spec2Repo}
\label{sec:benchmark}

We introduce Spec2Repo to evaluate the ability of language models to generate code for a complete software library from a behavioral specification across 150 repository-level tasks in five programming languages.
Given only a natural language description of the program and an empty workspace, the model is tasked with generating code for a complete repository that we evaluate by running unit tests to check the correctness of the submission.
Every problem in the dataset is constructed to satisfy two principles.
First, every test case in the test suite can be derived from the specification alone, and second, the specification describes only the public behavior of the target program while leaving the internal structure of the code to the~agent.

\subsection{Task Formulation}
\label{sec:task}

\begin{figure*}[t]
\centering
\includegraphics[width=\linewidth]{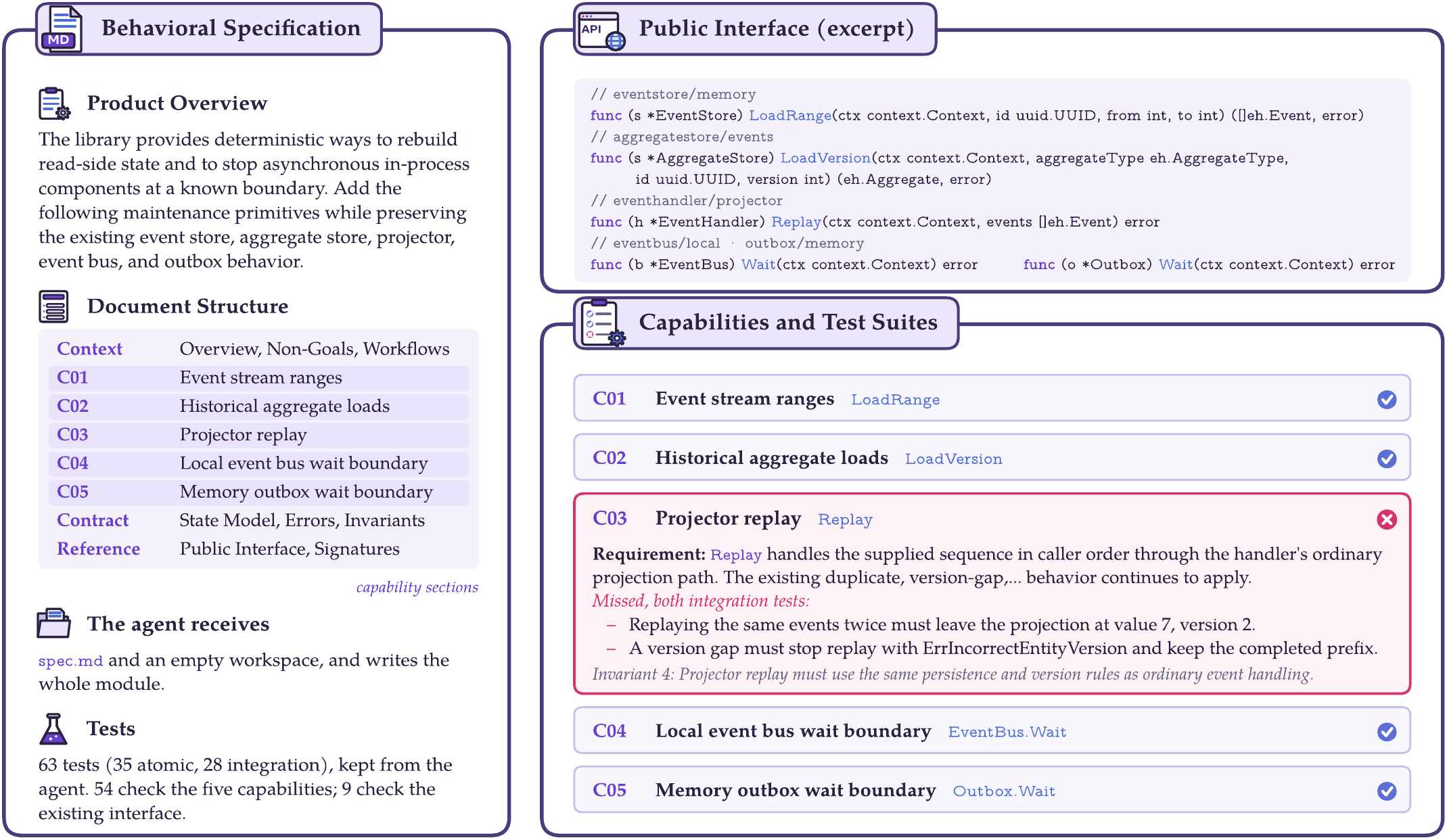}
\caption{\textbf{Components of a Spec2Repo task}, shown on a Go task. \emph{Left.} The behavioral specification, a single Markdown document that, with an empty workspace, is all the agent receives. It opens with a product overview, then organizes the requirements into context (overview, non-goals, workflows), one section per capability, a contract that applies across capabilities (state model, errors, invariants), and a reference section declaring the public interface. The tests stay hidden from the agent. \emph{Top right.} An excerpt of the declared public interface, the only symbols the tests may call. \emph{Bottom right.} The test suite grouped by capability. Each row names a capability and the interface it exercises, and a capability counts as delivered only when all of its tests pass. An undelivered capability is expanded to show its requirement, the failing tests, and the cross-section invariant they~check.}
\label{fig:sample}
\end{figure*}

Each task in the dataset is packaged in the Harbor format~\citep{harbor2026} and consists of a natural language description and a set of test cases for the problem (Figure~\ref{fig:sample}).
First, the specification is a single Markdown document that reads like user documentation from the perspective of an external user to specify the behavior of the target program.
It presents typical workflows, declares the function signature and types in the public interface, and groups the requirements into one section per capability, followed by the state model, error handling, and cross-view invariants.
Each requirement in the specification is written in EARS style~\citep{mavin2009ears} by pairing a triggering condition with the correct output for a given input across normal, boundary, and error cases.
Second, we use unit tests to verify the correctness of the generated code against the requirements in the specification.
Every test case in the test suite maps to the capability whose requirement it checks and is marked as atomic when checking a single requirement or integration when checking workflows across~components.

For each problem in the dataset, the agent receives only the specification and an empty workspace, and chooses the module layout, build configuration, and third-party dependencies on its own.
Because we run the unit tests to check the correctness of the generated code through the declared public interface alone, two repositories with different internal designs receive the same score when both pass all test cases.
To make the first principle verifiable, each test case in the test suite may call only symbols in the public interface and must map to a stated requirement, allowing us to construct a set of test cases without depending on the internal structure of the reference solution.
We also verify that the reference solution passes all test cases and that an interface-only stub fails all of them, while human reviewers inspect each problem in the dataset during construction (Section~\ref{sec:construction}).

\subsection{Benchmark Construction and Quality Control}
\label{sec:construction}

\begin{figure}[t]
\centering
\includegraphics[width=\linewidth]{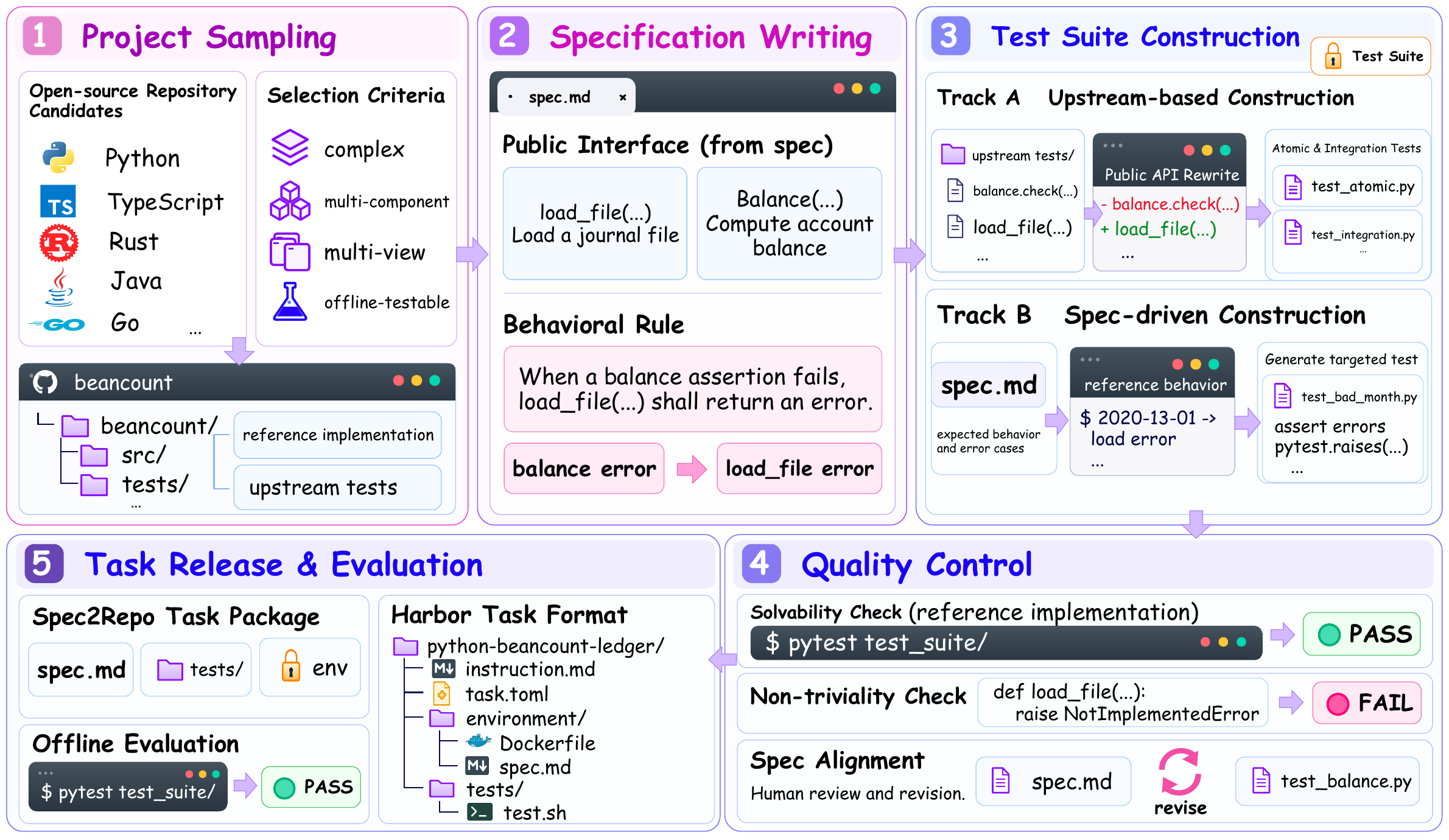}
\caption{\textbf{Construction pipeline of a Spec2Repo task}, illustrated on \texttt{beancount}. (1) \emph{Project sampling.} Open-source repositories in five languages are kept if they are complex, multi-component, multi-view, and testable offline, and the chosen project supplies a reference implementation and upstream tests. (2) \emph{Specification writing.} The specification declares the public interface and states behavioral rules as EARS requirements. (3) \emph{Test suite construction.} Track~A rewrites upstream tests to call only the public API, and Track~B generates targeted tests from the reference behavior and keeps those whose expectations follow from a stated requirement. Both yield atomic and integration tests. (4) \emph{Quality control.} Every test must pass on the reference implementation (solvability), fail on an interface-only stub that implements no behavior (non-triviality), and trace to a stated requirement under human review (specification alignment), and a failed check returns the task to stage 2 or 3. (5) \emph{Release.} The specification and hidden tests are packaged in the Harbor task format, and submissions are evaluated~offline.}
\label{fig:pipeline}
\end{figure}

A usable task instance needs a specification complete enough to implement the library and a set of test cases that stays within that specification.
We construct the set of test cases and specifications for Spec2Repo using a five-stage pipeline, as shown in Figure~\ref{fig:pipeline}.
In the first three stages, we select an open-source project from GitHub and construct its specification and test suite.
In the fourth stage, we verify the correctness of every test case against the conditions in Section~\ref{sec:task}, returning the task to an earlier stage whenever a check fails, and in the fifth stage we package and release the~task.

\textbf{Candidate selection.}
To select high-quality tasks from open-source projects on GitHub, we filter candidate repositories using strict quality criteria.
Each selected repository contains several thousand lines of code and coordinates multiple components.
It also exposes multiple public views over a shared data model, such as a command-line interface and a programmatic API, and provides a set of unit tests that runs offline.
Multi-component projects ensure that the agent's design decisions matter, and the unit tests in the repository provide a starting point for constructing the test suite.
To ensure that agents solve each task from the specification alone and not by recalling source code from the training data, we exclude projects whose core behavior follows a standardized, widely known~format.

\textbf{Specification writing.}
In each specification, we write every requirement as a triggering condition paired with the desired behavior of the target program so that we can use unit tests to verify the correctness of the output.
The specification defines the function signature and types along with public contracts and invariants, while leaving the internal structure of the code and helper functions to the~agent.

\textbf{Test construction.}
We construct a set of test cases for each problem across two tracks.
In Track~A, we start from the unit tests in the test set of the open-source project and remove test cases that access private state or non-public modules in the source code.
We then rewrite the remaining unit tests to call only the declared public interface.
In Track~B, we use the reference solution to generate a set of test cases for capabilities that do not have unit tests in the upstream project.
We keep a generated test case only when its expected output follows from a stated requirement in the specification.
After constructing the test cases in both tracks, we map each test case in the test suite to the sections of the specification that it checks, where one section defines its capability.
We also mark each test case as either atomic or integration and record the atomic unit tests that each integration test case~uses.

\textbf{Specification over upstream.}
In Spec2Repo, the specification alone defines the desired behavior of the software, and the capability serves as the basic unit in the dataset.
Because large language models are pre-trained on publicly available source code from GitHub, they can recall upstream solutions seen in the pre-training data.
Since each task instance is organized by capability, we defend against memorization by modifying the EARS requirements of a capability along with the unit tests associated with the task instance.
For well-known open-source projects, the specification departs from the upstream behavior in a few places, written in the same way as any other requirement.
We patch the reference solution so that it passes all test cases and verify that the original upstream library fails the unit tests that check these departures, ensuring that recalling source code from the training data does not suffice to pass the test cases (Appendix~\ref{app:audit}).

\textbf{Solvability check.}
To check the correctness of the test suite, we run every test case against the reference solution and return any test case that does not pass to test~construction.

\textbf{Non-triviality check.}
To verify that the test cases in the test suite are non-trivial, we execute all unit tests against an interface-only stub generated from the specification, and send any test case that passes on the stub back to test~construction.

\textbf{Specification alignment.}
We run static checks to reject any test case that calls a symbol not in the declared public interface or does not map to a section of the specification, and human reviewers inspect all 150 tasks to verify the correctness of the mapping.
When a test case depends on behavior of the reference solution that was omitted from the specification, the task returns to specification writing, and when a test case checks unstated or implementation-specific behavior, it returns to test construction.
A task is included in the benchmark only after it passes all checks, and we refer readers to Appendices~\ref{app:construction} and~\ref{app:quality} for additional details on these stages and~checks.

\subsection{Evaluation Protocol and Metrics}
\label{sec:protocol}

\looseness=-1
In our evaluation, we separate agent execution from test execution so that model performance on the benchmark depends only on the generated code and cannot exploit the evaluation harness.
During execution, the agent works in a Docker container with the language toolchain installed and network access limited to the model API and a package registry.
The agent must generate a program from the specification alone and is forbidden from downloading, inspecting, or copying any existing source code.
To evaluate the correctness of the generated code, we fetch the third-party dependencies declared by the submission from public registries, build the repository in a fresh container with no network access, and run the unit tests in the test suite.
The agent never sees the test cases or the reference solution.
If the generated code fails to build or omits symbols from the public interface, or if it depends on the target library itself or hangs when running unit tests, it fails to pass any test cases in the test~suite.

Evaluating code generation models with raw upstream unit tests and reporting only the overall fraction of passing test cases separates strong submissions from weak ones poorly at both ends.
At the low end, a large fraction of upstream tests are simple checks that almost any plausible program passes, which inflates model performance on the task for weak submissions.
At the high end, some upstream unit tests depend on the internal structure of the reference solution that an independent program rarely matches, so even the best-performing models remain below an artificial ceiling.
Spec2Repo removes this ceiling by construction, because we verify that the reference solution passes all test cases and that every test case calls only the declared public~interface.

For each test case in the test suite, the unit test checks a required behavior stated in the specification, and a capability combines several behaviors into one feature that a user of the software relies on.
Because a feature works for a user only when all of its behaviors work, Spec2Repo credits a capability in the dataset only when the generated code passes all test cases for that capability, and partial pass rates earn no credit.
This applies the all-tests rule from function-level and issue-level benchmarks to the smallest unit that a user relies on, while requiring a submission to pass every test case across an entire repository at once would credit almost no run.
Our primary metric to measure model performance on the benchmark is the functional completion rate (FCR), defined as the percentage of capabilities in the specification that pass all test cases.
Let $P$ be a submitted repository, $T$ the set of test cases for the task, and $C$ the set of capabilities in the specification.
For each test case $t \in T$, we execute the generated code of $P$ to check the correctness of the output and record a binary result $r(t, P) \in \{0, 1\}$, where each test case maps to a capability $c(t) \in C$.
Using $T_c = \{t \in T : c(t) = c\}$ to denote the set of test cases for capability~$c$, we compute the functional completion rate of the submission $P$ on the benchmark as
\begin{equation}
\mathrm{FCR}(P) = \frac{1}{|C|} \sum_{c \in C} \prod_{t \in T_c} r(t, P).
\label{eq:fcr}
\end{equation}
We also report the test pass rate, defined as the percentage of test cases that pass, and whether the task is considered solved, which requires the submission to pass all test~cases,
\begin{equation}
\mathrm{Pass}(P) = \frac{1}{|T|} \sum_{t \in T} r(t, P), \qquad \mathrm{Res}(P) = \prod_{t \in T} r(t, P).
\label{eq:pass_res}
\end{equation}

\begin{table}[t]
\centering
\small
\begin{tabular}{lrrrr}
\toprule
\rowcolor{SRLavender}
\textbf{Metric} & \textbf{Median} & \textbf{Mean} & \textbf{Min} & \textbf{Max} \\
\midrule
Specification words & 3,796 & 4,672.8 & 1,078 & 18,287 \\
Specification lines & 355.5 & 553.2 & 133 & 2,880 \\
Tests & 97.0 & 110.6 & 63 & 322 \\
Atomic tests & 45.5 & 60.2 & 30 & 231 \\
Integration tests & 43.0 & 49.2 & 25 & 169 \\
Capabilities & 12.5 & 13.1 & 2 & 28 \\
Cross-view invariants & 8.0 & 7.9 & 0 & 23 \\
\bottomrule
\end{tabular}
\caption{Summary statistics for the 150 Spec2Repo tasks across five programming languages (67 Python, 28 TypeScript, 24 Rust, 17 Java, and 14~Go).}
\label{tab:dataset_stats}
\end{table}

\subsection{Dataset Statistics}
\label{sec:statistics}

\begin{figure*}[t]
\centering
\includegraphics[width=\linewidth]{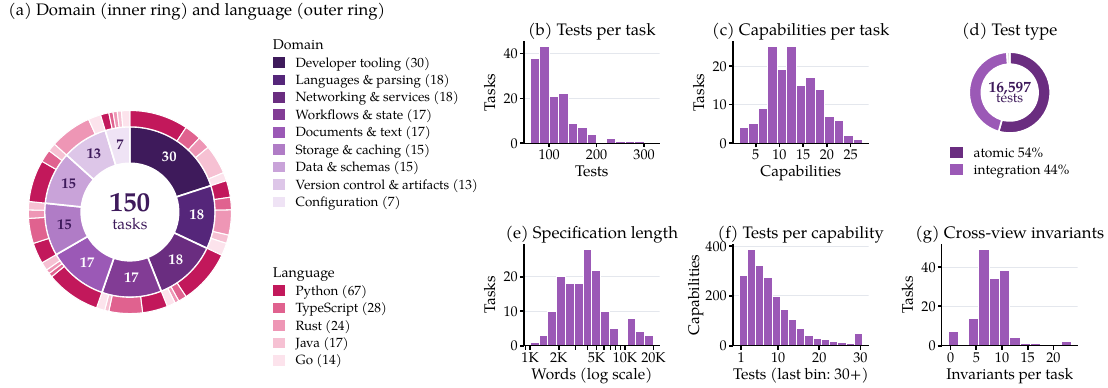}
\caption{\textbf{Distribution of the 150 Spec2Repo tasks.} (a) Application domain (inner ring, with task counts) and implementation language (outer ring). (b)--(g) Per-task distributions of the number of tests, the number of capabilities, the test type over all tests (atomic tests check a single requirement, integration tests a workflow across components), specification length in words, tests per capability, and cross-view invariants, the properties that must agree across the library's public views, such as its CLI and its programmatic~API.}
\label{fig:task_dist}
\end{figure*}

Figure~\ref{fig:task_dist} shows the distribution of the 150 tasks in the dataset across Python, TypeScript, Rust, Java, and Go, from domain-specific libraries and state machines to compilation pipelines and database query or event-sourcing engines.
The summary statistics of the dataset are shown in Table~\ref{tab:dataset_stats}.
Across all tasks, the test suite contains a total of 16,597 test cases and the specifications contain 700,921 words across 1,962 capabilities, with per-task medians of 97 test cases, 3,796 words, and 12.5 capabilities.
To solve a typical task in the dataset, the agent needs to translate several thousand words of natural language descriptions into a working repository.
Because the open-source projects in our dataset coordinate multiple components and expose multiple public views over shared state, a large fraction of the requirements in the specifications span multiple components.
As a result, integration test cases are nearly as common as atomic test cases in the test suite, with medians of 43 and 45.5 test cases per task.
These public views also give rise to cross-view invariants requiring interfaces such as a command-line tool and a programmatic API to report the same state, with a median of eight such invariants per task.
The results of breaking these dataset statistics down for each programming language are listed in Table~\ref{tab:language_stats}.

\begin{table}[t]
\centering
\small
\setlength{\tabcolsep}{4pt}
\begin{tabular}{lrrrrrr}
\toprule
\rowcolor{SRLavender}
\textbf{Language} & \textbf{Tasks} & \textbf{Words} & \textbf{Lines} & \textbf{Tests} & \textbf{Capab.} & \textbf{CVI} \\
\midrule
Python & 67 & 2,846 & 319 & 88 & 14 & 8 \\
TypeScript & 28 & 3,838 & 246.5 & 133 & 11 & 6 \\
Rust & 24 & 9,547 & 1,331 & 113 & 11.5 & 8 \\
Java & 17 & 4,471 & 333 & 114 & 13 & 8 \\
Go & 14 & 3,683 & 382 & 69 & 6 & 10 \\
\midrule
\rowcolor{SRPink}
All & 150 & 3,796 & 355.5 & 97 & 12.5 & 8 \\
\bottomrule
\end{tabular}
\caption{Per-language breakdown of Spec2Repo. All columns except Tasks report per-task medians of specification words and lines, tests, capabilities, and cross-view invariants~(CVI).}
\label{tab:language_stats}
\end{table}

\section{Experiments and Results}
\label{sec:experiments}

\subsection{Experimental Setup}
\label{sec:setup}

In our experiments, we evaluate the performance of code generation models across all problems in the dataset using six frontier language models with high reasoning effort: Qwen 3.8 Max, Kimi K3, DeepSeek V4 Pro, GLM 5.3, Claude Opus 5, and GPT 5.6 Sol.
Each model is evaluated under both the minimal bash-only agent \texttt{mini-swe-agent} v2.4.6 and a production CLI agent, Claude Code or Codex for GPT 5.6 Sol, equipped with file search, code editing, and sub-process execution.
For each task in the dataset, every run executes in a fresh Docker container with an 8-hour wall-clock budget.
As described in Section~\ref{sec:protocol}, we measure model performance on the benchmark using FCR as our primary metric alongside the test pass rate and the percentage of problems solved, and we also count almost-resolved tasks, defined as tasks with at most one undelivered capability.
The results of our experiments are summarized in Table~\ref{tab:leaderboard}.

\begin{table*}[t]
\centering
\small
\resizebox{0.95\textwidth}{!}{%
\renewcommand{\textbf}[1]{{\bfseries #1}}%
\renewcommand{\arraystretch}{1.1}%
\begin{tabular}{@{}lcccccc>{\columncolor{SRPink}[\tabcolsep][0pt]}c<{\hspace{1.6em}}@{}}
\toprule
\multirow{2}{*}{\textbf{Model}} & \textbf{Python} & \textbf{Java} & \textbf{Rust} & \textbf{TypeScript} & \textbf{Go} & \multirow{2}{*}{\textbf{\#(Alm.) Res.}} & \multirow{2}{*}{\textbf{Overall}} \\
 & \textbf{FCR} & \textbf{FCR} & \textbf{FCR} & \textbf{FCR} & \textbf{FCR} & & \\
\midrule
\multicolumn{8}{c}{\cellcolor{SRLavender}\textit{\textbf{mini-swe-agent}}} \\
\midrule
\makebox[1.3em][c]{\raisebox{-0.2em}{\includegraphics[height=1.05em]{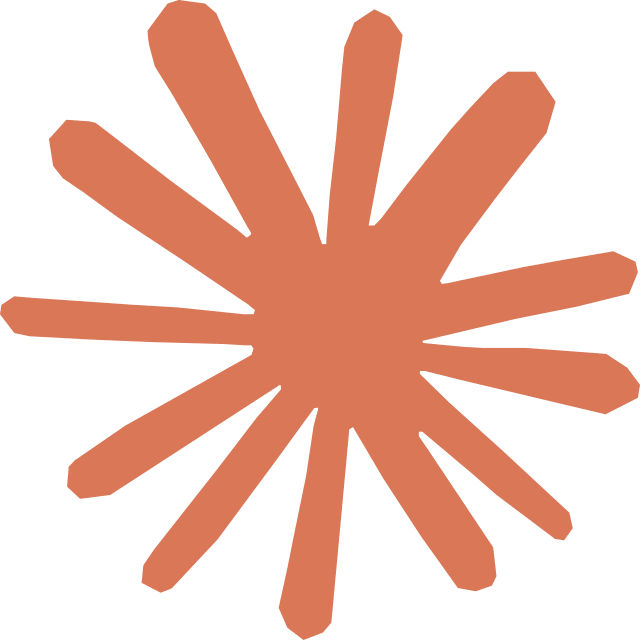}}}\hspace{0.45em}Claude Opus 5
& \textbf{80.4}
& \textbf{70.9}
& \textbf{72.5}
& \underline{61.1}
& \textbf{66.8}
& \textbf{(41) / 13}
& \textbf{73.2} \\

\makebox[1.3em][c]{\raisebox{-0.2em}{\includegraphics[height=1.05em]{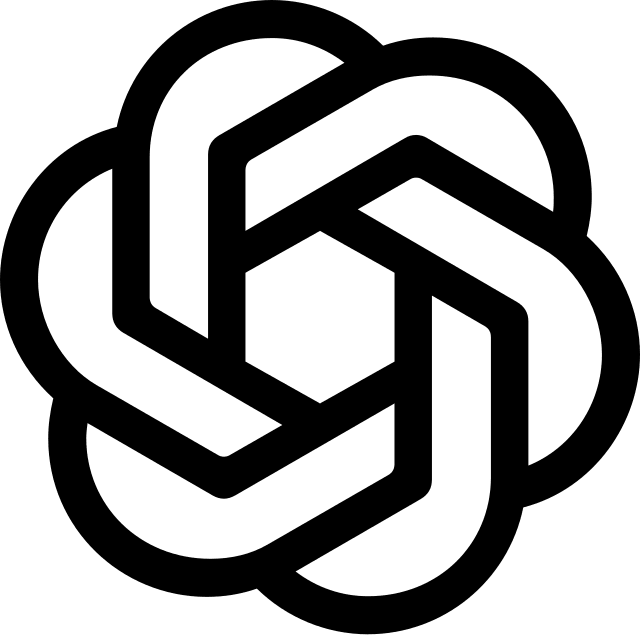}}}\hspace{0.45em}GPT 5.6 Sol
& \underline{71.9}
& \underline{69.0}
& \underline{62.2}
& \textbf{61.6}
& \underline{56.4}
& \underline{(25) / 11}
& \underline{66.6} \\

\makebox[1.3em][c]{\raisebox{-0.2em}{\includegraphics[height=1.05em]{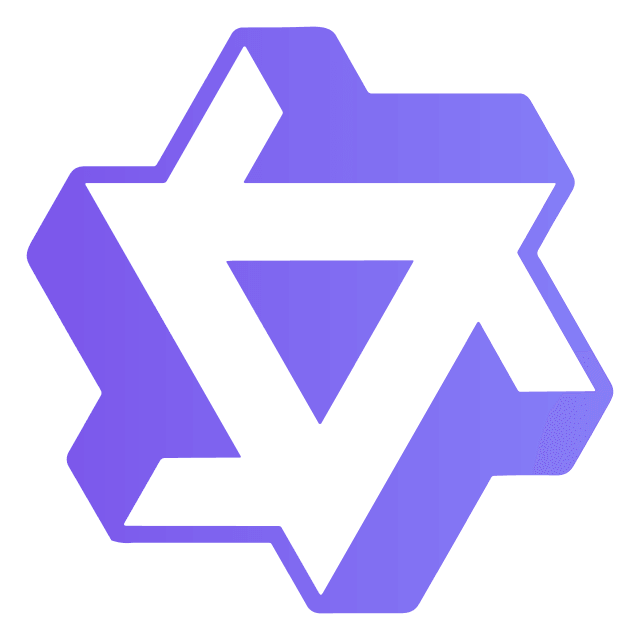}}}\hspace{0.45em}Qwen 3.8 Max
& 63.8
& 54.6
& 58.8
& 57.3
& 52.9
& (12) / 6
& 59.7 \\

\makebox[1.3em][c]{\raisebox{-0.2em}{\includegraphics[height=1.05em]{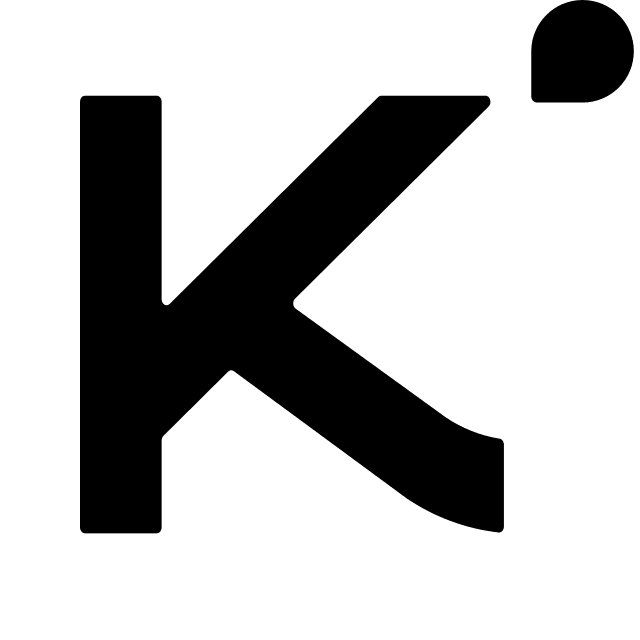}}}\hspace{0.45em}Kimi K3
& 56.1
& 53.8
& 51.3
& 53.1
& 54.0
& (14) / 4
& 54.3 \\

\makebox[1.3em][c]{\raisebox{-0.2em}{\includegraphics[height=1.05em]{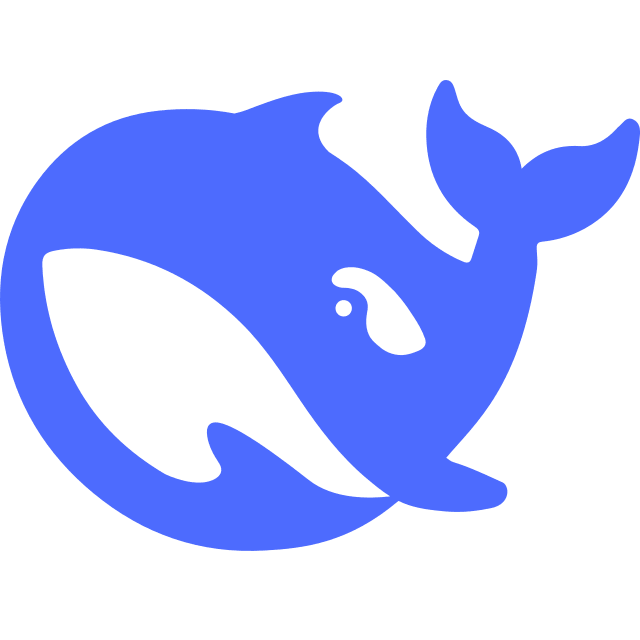}}}\hspace{0.45em}DeepSeek V4 Pro
& 54.0
& 46.6
& 40.7
& 50.2
& 43.8
& (10) / 5
& 49.4 \\

\makebox[1.3em][c]{\raisebox{-0.2em}{\includegraphics[height=1.05em]{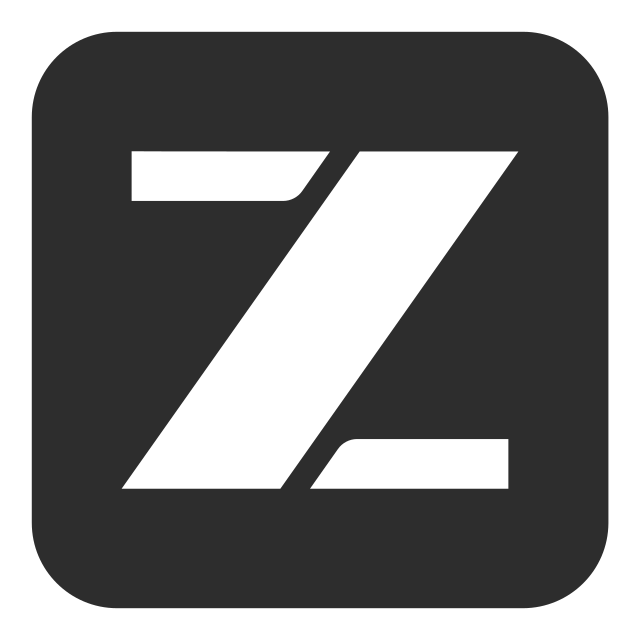}}}\hspace{0.45em}GLM 5.3
& 50.2
& 53.8
& 42.5
& 40.8
& 41.5
& (9) / 6
& 46.8 \\

\midrule
\multicolumn{8}{c}{\cellcolor{SRLavender}\textit{\textbf{CLI Agent}}} \\
\midrule
\makebox[1.3em][c]{\raisebox{-0.2em}{\includegraphics[height=1.05em]{assets/logos/claude-color.png}}}\hspace{0.45em}Claude Opus 5
& \textbf{78.9}
& \underline{69.2}
& \textbf{64.2}
& \textbf{67.7}
& \textbf{64.5}
& \textbf{(35) / 13}
& \textbf{72.0} \\

\makebox[1.3em][c]{\raisebox{-0.2em}{\includegraphics[height=1.05em]{assets/logos/openai.png}}}\hspace{0.45em}GPT 5.6 Sol$^{\dagger}$
& \underline{70.5}
& \textbf{73.1}
& 60.6
& 63.5
& 49.8
& \underline{(25) / 12}
& \underline{66.0} \\

\makebox[1.3em][c]{\raisebox{-0.2em}{\includegraphics[height=1.05em]{assets/logos/qwen-color.png}}}\hspace{0.45em}Qwen 3.8 Max
& 58.2
& 55.8
& \underline{64.0}
& 49.1
& 46.8
& (14) / 6
& 56.1 \\

\makebox[1.3em][c]{\raisebox{-0.2em}{\includegraphics[height=1.05em]{assets/logos/kimi.png}}}\hspace{0.45em}Kimi K3
& 64.3
& 63.7
& 57.9
& \underline{63.9}
& \underline{52.5}
& (17) / 7
& 62.0 \\

\makebox[1.3em][c]{\raisebox{-0.2em}{\includegraphics[height=1.05em]{assets/logos/deepseek-color.png}}}\hspace{0.45em}DeepSeek V4 Pro
& 45.0
& 49.0
& 45.8
& 49.1
& 41.5
& (8) / 5
& 46.0 \\

\makebox[1.3em][c]{\raisebox{-0.2em}{\includegraphics[height=1.05em]{assets/logos/zai-glm.png}}}\hspace{0.45em}GLM 5.3
& 52.1
& 56.0
& 56.9
& 49.6
& 41.4
& (9) / 4
& 51.8 \\
\bottomrule
\end{tabular}%
}
\caption{Main results on Spec2Repo: FCR (\%) per language (67 Python, 17 Java, 24 Rust, 28 TypeScript, and 14 Go tasks) and over all 150 tasks. Six models run under \texttt{mini-swe-agent} and under a CLI agent, which is Claude Code unless marked $^{\dagger}$ (Codex). In the \#(Alm.) Res. column, the number in parentheses counts almost-resolved tasks (at most one capability undelivered) and the number after it counts resolved tasks. Within each scaffold, \textbf{bold} marks the best result and \underline{underline} the second best.}
\label{tab:leaderboard}
\end{table*}

\subsection{Overall Performance on Spec2Repo}
\label{sec:main_results}

\textbf{How close are current agents to delivering a full specification?}
Our experiments show that all models are far from solving the benchmark.
Even the best-performing model configuration, Claude Opus 5 with \texttt{mini-swe-agent}, is able to deliver 73.2\% of the capabilities in the dataset and resolves only 13 tasks, while 118 of the 150 tasks are not solved by any configuration.
Among open-weight models, the best performance on the benchmark is achieved by Kimi K3 with Claude Code at 62.0\% FCR.
We also find that model performance on the task changes by at most 7.7 percentage points across the two agent scaffolds, where the largest improvements come from fewer submissions that score zero.
Current coding agents are therefore able to solve a large fraction of the capabilities in a specification, yet rarely resolve the complete~repository.

Breaking model performance down for each programming language shows where the generated code fails.
Across the benchmark, FCR drops from 62.1\% on Python tasks to 51.0\% on Go tasks.
In Java and Rust, roughly one submission in eight fails to pass any test cases in the test suite, primarily because a function signature in the generated code departs from the specification and prevents the unit tests from compiling.
On Go tasks, the generated code almost always compiles, yet passes the lowest fraction of test cases among all five programming languages at 80.0\%, so its capabilities fail due to incorrect runtime behavior.
For statically typed languages such as Java and Rust, generating code whose public interface matches the problem specification is by itself a major part of the~problem.

\subsection{Most Tests Pass, but Capabilities Fail}
\label{sec:pass}

\begin{figure}[t]
\centering
\includegraphics[width=\linewidth]{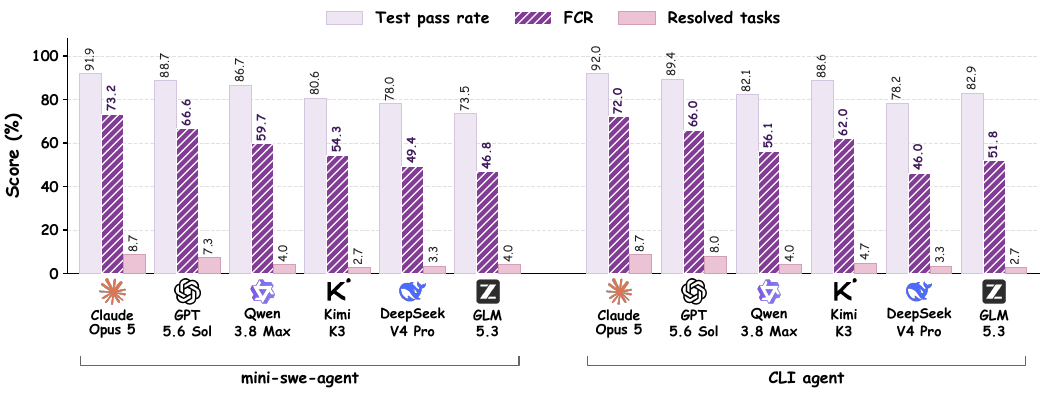}
\caption{\textbf{Passing tests is not delivering software.} For six models, each run under the minimal scaffold \texttt{mini-swe-agent} and a production CLI agent, the bars report test pass rate (share of individual tests passed), functional completion rate (FCR, share of specified capabilities whose tests all pass), and resolved tasks (tasks with every capability delivered). Every configuration passes most tests, yet FCR trails test pass rate by 19 to 32 points and no configuration resolves more than 8.7\% of~tasks.}
\label{fig:teaser}
\end{figure}

\begin{figure}[tb]
\centering
\includegraphics[width=\linewidth]{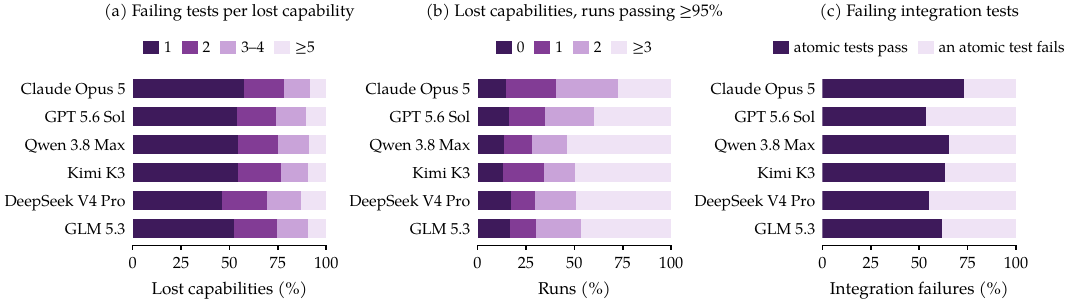}
\caption{\textbf{Capabilities are lost to one or two failing behaviors.} A capability is lost in a run when any of its tests fails, with each row pooling one model's runs across both scaffolds. (a) Number of failing tests in each lost capability. (b) Number of capabilities lost by runs passing at least 95\% of the benchmark's tests. (c) Failing integration tests (checking multi-component workflows) split by whether the atomic tests of the chained parts all pass. In most failures every individual part works, so the error lies in the hand-off between~parts.}
\label{fig:nearmiss}
\end{figure}

\textbf{Why do most tests pass while capabilities fail?}
We find that models leave capabilities in the dataset nearly complete, even though a user of the software relies on each capability working as a whole.
We observe that undelivered capabilities in our experiments tend to have only one or two failing test cases in the test suite, and roughly half of them fail on a single test case (Figure~\ref{fig:nearmiss}a).
For each problem in the dataset, a capability is checked by an average of eight unit tests in the test suite, where each test case checks a required behavior stated in the specification that a user relies on together with the others.
Because a user who hits a missed behavior in the specification encounters a broken feature, a small number of failing test cases breaks several features at once.
Among the 611 runs that pass at least 95\% of the test cases in the test suite, 84.9\% still leave at least one capability undelivered (Figure~\ref{fig:nearmiss}b).
For instance, on the Go task \texttt{alertmanager}, the generated code from Claude Opus 5 with Claude Code passes 69 of the 72 test cases, with one failing test case in each of the three capabilities on an output of the target program that a user would act upon.
Specifically, a matcher whose value needs escaping stops matching after being printed and parsed back, and comparing two delivery receipts fails to produce the correct output on a changed delivery error.
On the third capability in the specification, the generated code fails to check the correctness of a delivery receipt that names an alert group no route produced, so the model fails to solve any of the three capabilities.
Because the specification divides the software into those three features and a user relies on each feature as a whole, the test pass rate counts the unit tests that pass at 95.8\%, and FCR counts features that pass all test cases at~0\%.

\textbf{Where do capabilities fail?}
We find that capabilities fail at the hand-offs between components in the generated code.
Across the benchmark, integration test cases make up 44.5\% of all test cases in the test suite yet account for 52.1\% of the failures in capabilities that miss one or two test cases.
They also pass less often than atomic tests for all models on the benchmark, at 87.1\% compared to 91.5\%.
Among the multi-component tests in the test suite labeled with the atomic unit tests they build on, 60.0\% of failures occur when the submission passes all of those atomic tests (Figure~\ref{fig:nearmiss}c). This shows that the model is able to generate code for each part on its own and only the hand-off between parts fails.
We observe that the agent misses these behaviors because it reads the specification one section at a time and implements each operation against the section that defines it.
When the submission passes the underlying atomic test cases, integration test cases whose requirements span multiple sections of the specification fail 8.0\% of the time, compared to 5.7\% within a single section.
On the Python task \texttt{agate}, for example, the generated code from Claude Opus 5 with \texttt{mini-swe-agent} implements the desired behavior of the aggregation section, producing one row per group with its key and aggregate columns.
It also returns the correct outputs on a join--group--sum workflow, yet omits the row names that the state-model section of the specification requires on every grouped table.
We also find that agents rarely write unit tests to check these hand-offs on their own: only 18.3\% of the unit tests written by the models combine interfaces from two or more capabilities, compared to 36.1\% of the integration test cases in the test suite.
Because the model generates code and unit tests to verify the correctness of each section one at a time, it satisfies each local requirement in the specification while missing the behaviors that connect one section to~another.

\subsection{How Missed Capabilities Fail}
\label{sec:failure}

\textbf{Is the code missing or wrong?}
In the vast majority of failed capabilities, the code for the requirement exists in the submission but is wrong.
To analyze the types of errors in the generated code, we sample 1,000 of the 8,114 undelivered capabilities from our runs along with one failing test case in the test suite for each capability.
For each problem in the dataset, we map that test case to the requirement in the specification and to the lines of code in the submission, and we run the unit tests whenever reading the source code alone does not make the cause of the error clear (Appendix~\ref{app:failure}).
Across the 948 failures in our sample attributable to the generated code, we observe that 71.5\% contain source code for the requirement that fails to produce the correct output for a given input, leaves inconsistent state in the data model, raises the wrong error, or crashes.
In the remaining problems in the dataset, we find that 22.7\% have no source code in the submission to check the correctness of the input condition, and in 5.8\% the public interface called by the unit test is missing from the generated~code.

\textbf{What do agents leave unhandled?}
We observe that models leave edge cases unhandled far more often than normal behaviors in the specification.
In our sample of failures, invalid inputs and error conditions together with boundary values make up 30.0\% of all failures in the test suite, yet they account for 41.4\% of the problems where no source code in the submission handles the condition.
For these edge-case requirements in the specification, 31.3\% of failures occur because the generated code never checks the correctness of the input condition at all.
By comparison, missing checks account for only 8.0\% of failures for consistency across views and 3.3\% for output formatting, where even the less capable models almost always write code for the requirement that produces incorrect outputs.
At the component hand-offs analyzed in Section~\ref{sec:pass}, we find that the code for the requirement exists in the submission but is wrong in 67.6\% of failed integration test cases in the test suite.
For these multi-component failures, the failing requirement in the specification involves state carried across operations or agreement between public views at 35.3\% compared to 16.7\% for atomic unit~tests.

\subsection{Agents Stop When Their Own Tests Pass}
\label{sec:trajectory}

To evaluate the behavior of the models before submission, we analyze the execution transcripts of all 1,800 runs on the benchmark.
The results are shown in Table~\ref{tab:trajectory}, which reports the median number of steps and test commands per run.
Here, a step is one model turn that calls a tool, and a test command is a call that runs the unit tests written by the agent with \texttt{pytest}, \texttt{npm test}/\texttt{vitest}/\texttt{jest}, \texttt{cargo test}, \texttt{mvn test}, or \texttt{go test}. Figure~\ref{fig:commands} shows the distribution of tool calls for all models on the~benchmark.

\begin{table}[t]
\centering
\small
{%
\renewcommand{\textbf}[1]{{\bfseries #1}}%
\renewcommand{\arraystretch}{1.1}%
\setlength{\tabcolsep}{5pt}%
\begin{tabular}{@{}l ccc c ccc@{}}
\toprule
\multirow{2}{*}{\textbf{Model}} & \multicolumn{3}{c}{\cellcolor{SRLavender}\textit{\textbf{mini-swe-agent}}} & & \multicolumn{3}{c}{\cellcolor{SRLavender}\textit{\textbf{CLI Agent}}} \\
\cmidrule(lr){2-4}\cmidrule(lr){6-8}
 & \textbf{Steps} & \textbf{Out (K)} & \textbf{Tests} & & \textbf{Steps} & \textbf{Out (K)} & \textbf{Tests} \\
\midrule
\makebox[1.3em][c]{\raisebox{-0.2em}{\includegraphics[height=1.05em]{assets/logos/claude-color.png}}}\hspace{0.45em}Claude Opus 5 & 60 & 171 & 18 & & 63.5 & 163 & 15 \\
\makebox[1.3em][c]{\raisebox{-0.2em}{\includegraphics[height=1.05em]{assets/logos/openai.png}}}\hspace{0.45em}GPT 5.6 Sol & 25 & 28 & 5 & & 28$^{\dagger}$ & 35 & 6 \\
\makebox[1.3em][c]{\raisebox{-0.2em}{\includegraphics[height=1.05em]{assets/logos/qwen-color.png}}}\hspace{0.45em}Qwen 3.8 Max & 130 & 270 & 45 & & 105 & 271 & 32 \\
\makebox[1.3em][c]{\raisebox{-0.2em}{\includegraphics[height=1.05em]{assets/logos/kimi.png}}}\hspace{0.45em}Kimi K3 & 49 & 117 & 12.5 & & 79.5 & 202 & 23 \\
\makebox[1.3em][c]{\raisebox{-0.2em}{\includegraphics[height=1.05em]{assets/logos/deepseek-color.png}}}\hspace{0.45em}DeepSeek V4 Pro & 142.5 & 160 & 12.5 & & 97.5 & 201 & 13 \\
\makebox[1.3em][c]{\raisebox{-0.2em}{\includegraphics[height=1.05em]{assets/logos/zai-glm.png}}}\hspace{0.45em}GLM 5.3 & 86 & 136 & 24 & & 94 & 144 & 33 \\
\bottomrule
\end{tabular}%
}
\caption{Per-run medians of trajectory statistics. Steps counts tool-calling turns, Out (K) gives output tokens in thousands, and Tests counts test-runner commands. $^{\dagger}$Codex.}
\label{tab:trajectory}
\end{table}

\begin{figure}[tb]
\centering
\includegraphics[width=\linewidth]{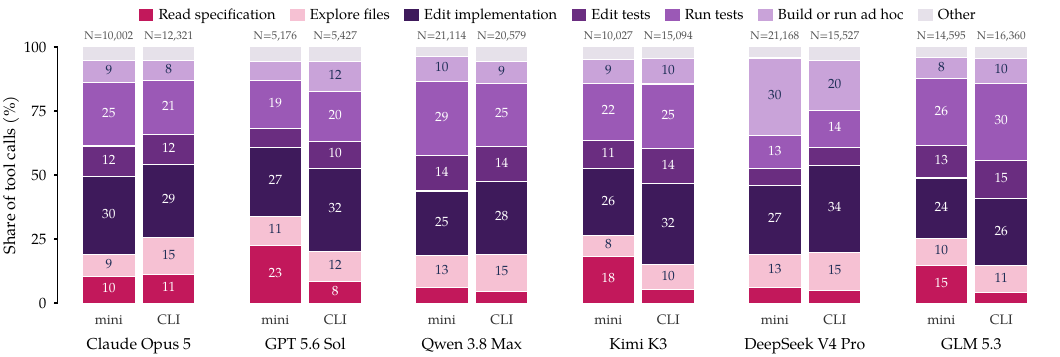}
\caption{\textbf{How agents spend their tool calls.} Each pair of bars shows one model under \texttt{mini-swe-agent} and the CLI agent, giving the share of tool calls per category averaged over the 150 runs, with total call count $N$ shown above. Tool calls are grouped by tool name and command text into reading the specification, exploring other files, editing implementation or test files (by file path), running the language test runner, building or running code ad hoc, and other calls (setup, planning, and submission). A call that both writes a test file and runs tests counts in both~categories.}
\label{fig:commands}
\end{figure}

\begin{figure}[tb]
\centering
\includegraphics[width=\linewidth]{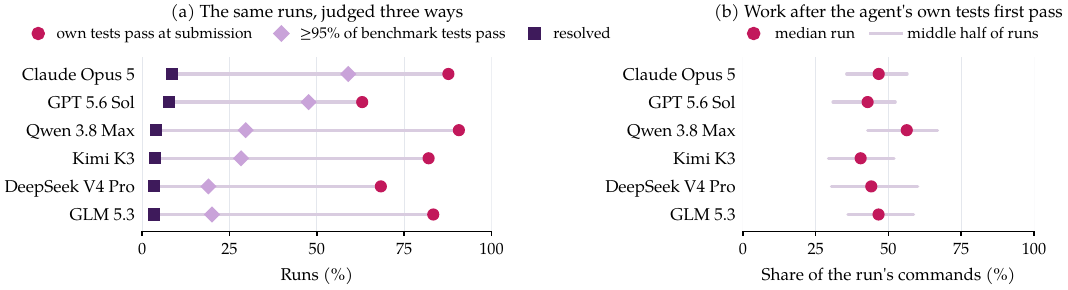}
\caption{\textbf{Agents are convinced long before they are correct.} Each row pools one model's runs across both scaffolds. (a) The same runs judged three ways: the share whose own agent-written tests all pass in the final test run before submission, the share passing at least 95\% of Spec2Repo's hidden tests, and the share resolving the task. The connecting line marks the gap between what an agent's own tests report and what it delivers. (b) Among runs whose own tests all pass at some point, the share of commands issued after that first full pass. Each dot marks the median run and the line spans the middle half of~runs.}
\label{fig:verdicts}
\end{figure}

\textbf{Why do agents submit incomplete repositories?}
The errors analyzed in Sections~\ref{sec:pass} and~\ref{sec:failure} remain in the generated code at submission because agents rely on passing the unit tests they wrote as evidence that the problem is considered solved.
In our experiments across all 1,800 runs, 1,771 runs end with the agent submitting on its own, and in 79.2\% of runs the submission passes all test cases in its own unit tests on the last test execution before submission (Figure~\ref{fig:verdicts}a).
Even so, those runs deliver no more of the capabilities in the dataset than the average run, where model performance on the benchmark reaches a mean FCR of 60\% compared to 59\% across all runs.
This suggests that passing the unit tests written by the model says very little about how much of the problem specification the generated code actually~delivers.

\looseness=-1
\textbf{Do the agents' own tests detect these failures?}
No, because the same reading of the specification determines both the source code that the model generates and the unit tests that it writes.
The behaviors that an agent misses are rarely unsolvable. In capabilities that miss one or two test cases, a failing test case in the test suite is passed on average by half of the other model configurations on the same problem, and by none of them in only 9.6\% of cases. This shows that which behaviors fail depends on how the model reads the specification.
Because the agent's own unit tests come from that same reading of the specification, they call into 71.7\% of the undelivered capabilities and 70.0\% of the delivered ones, checking the behavior of the generated code.
In our sample of single-test failures in the test suite, we check whether the unit tests written by the model verify the correctness of the failing requirement, and we find that they do so in 31.5\% of cases. In two thirds of those problems in the dataset, the unit test checks for the same wrong output as the generated code (Appendix~\ref{app:failure}).
On the \texttt{alertmanager} task from Section~\ref{sec:pass}, the agent runs its own unit tests before submitting and passes all test cases, yet its tests check only receipts with different receiver names and printable matchers, missing all three behaviors that failed.
When the model misreads a requirement in the specification, the same error appears in both the source code and the unit tests, and any requirement that the model overlooks is missing from the test cases as~well.

\Needspace{6\baselineskip}
\subsection{Efficiency of Agent Runs}
\label{sec:cost}

\textbf{Does more effort help?}
We find that taking more steps or running more unit tests does not improve model performance on the task when agents spend the extra effort re-testing the same reading of the specification.
Within each model configuration, runs that take more steps than the median achieve a higher FCR on the benchmark in only 2 of the 12 configurations, and runs that execute more test commands achieve higher performance on the benchmark in only 3 of the 12 configurations (Table~\ref{tab:trajectory}).
In runs where the agent passes all test cases in its own unit tests at some point, nearly half of all tool commands are executed after that first full pass (Figure~\ref{fig:verdicts}b).
Most of these runs continue writing unit tests to check the correctness of the generated code and fixing the errors that those unit tests expose, yet they achieve no higher FCR than runs whose unit tests never fail again after the first pass, at 59\% compared to 62\%~FCR.
Because those extra steps only run unit tests that come from the same reading of the specification as the source code, the unit tests pass without checking for requirements that reading~missed.

\begin{figure}[tb]
\centering
\includegraphics[width=\linewidth]{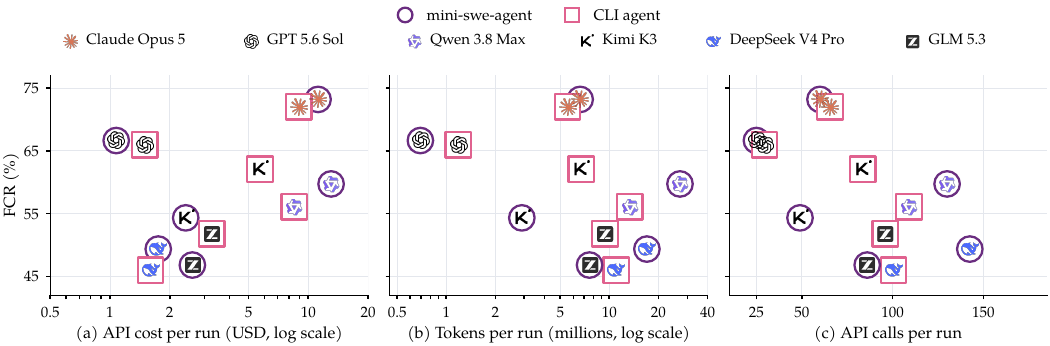}
\caption{\textbf{Spending more does not deliver more.} Each marker represents one configuration, with its logo showing the model and its frame the scaffold. The vertical axis shows FCR across the 150 tasks, and the horizontal axes show per-run medians of (a) API cost at list price with caching, (b) input and output tokens, and (c) API~calls.}
\label{fig:efficiency}
\end{figure}

Across model configurations as well, our experimental results show that spending more money or tokens does not improve the performance of the model on the benchmark (Figure~\ref{fig:efficiency}).
The best-performing model, Claude Opus 5 with \texttt{mini-swe-agent}, is able to solve 73.2\% of the capabilities in the dataset at a median API cost of \$11.20 per run.
By comparison, GPT 5.6 Sol under the same scaffold achieves 66.6\% FCR for \$1.08 per run, less than a tenth of the cost, and Qwen 3.8 Max spends more than either model at \$13.02 per run while achieving 59.7\% FCR.
The total number of tokens and API calls shows the same pattern for all models on the benchmark: under \texttt{mini-swe-agent}, Qwen 3.8 Max and DeepSeek V4 Pro process 39 and 25 times as many tokens per run as GPT 5.6 Sol.
In addition, DeepSeek V4 Pro makes 143 API calls compared to 25 for GPT 5.6 Sol, yet both models achieve lower model performance on the benchmark.
Within each individual configuration as well, costlier runs are not able to solve more of the problems in the~dataset.

\FloatBarrier 
\section{Conclusion}
\label{sec:conclusion}

We introduced \textbf{Spec2Repo} to evaluate the ability of language models to build complete software repositories when the problem specification alone defines the desired behavior of the software.
In our benchmark, the test cases in the test set check the correctness of the generated code through the declared public interface alone.
Each test case maps to a stated requirement, and model performance on the task is measured for each capability.
Our experiments show that even the best-performing model passes 91.9\% of the unit tests in the test suite yet is able to solve only 73.2\% of the capabilities in the dataset and resolves 8.7\% of the problems.
We observe that failed capabilities miss only one or two behaviors at the hand-offs between components, where in most cases the code for the requirement exists in the submission but is wrong.
We also find that models stop once they pass the unit tests they wrote from the same reading of the specification as the generated code.
Checking the correctness of the generated code must therefore rely on the problem specification independently of the model's implementation.
We hope that Spec2Repo serves as a useful benchmark to measure progress toward coding agents that stop when the generated code is correct, and not merely when they are~convinced.

\clearpage
\appendix
\section{Author Contributions}
\label{app:author-contributions}
\textbf{Chuan Xiao} and \textbf{Zhengbo Jiao} conceived and jointly led the Spec2Repo project, designed the benchmark around behavioral specifications and hidden test cases that call each submission through its declared public interface alone, oversaw the construction of the initial tasks and subsequent dataset revisions, and did much of the writing and editing of the paper.
\textbf{Yiming Cheng} helped launch Spec2Repo and organized the contributor group, coordinated work across task construction and evaluation, and helped participants agree on how to interpret requirements in the specification and apply the evaluation criteria.
\textbf{Juanxi Tian} and \textbf{Bingxiang He} contributed to benchmark design and testing, ran and inspected successive task implementations, reviewed edits to specifications and test cases in the test suite to recommend revisions, and gave feedback on the evaluation methodology and the presentation of experimental results in the paper.
\textbf{Weiwei Xu} organized and ran the evaluation experiments throughout the development of the benchmark, maintained the records of test outcomes and model performance on the benchmark across revisions, and helped compare dataset versions to assess the effects of design~changes.

\section{Comparison with Prior Benchmarks}
\label{app:comparison}

The comparison of Spec2Repo with existing benchmarks for code generation is shown in Table~\ref{tab:app_comparison}.
In this table, the task-design columns describe the natural language prompt given to the model and the initial state of the repository.
They also record whether the model must design the internal structure of the code on its own and whether the specification departs from the source project.
Similarly, the grading-design columns show how each dataset defines the desired behavior of the target program and whether unit tests in the test suite call only the declared public interface.
In addition, they indicate whether all test cases are derived from the specification to verify the output of a submission and whether model performance on the benchmark is measured for each capability in the dataset.

\begin{table}[ht]
\centering
\footnotesize
{\renewcommand{\textbf}[1]{{\bfseries #1}}\renewcommand{\arraystretch}{1.12}\setlength{\tabcolsep}{2.6pt}
\resizebox{\linewidth}{!}{%
\begin{tabular}{@{}l cccc l cccc ccr@{}}
\toprule
 & \multicolumn{4}{c}{\textbf{Task design}} & \multicolumn{5}{c}{\textbf{Grading design}} & \multicolumn{3}{c}{\textbf{Dataset}} \\
\cmidrule(lr){2-5}\cmidrule(lr){6-10}\cmidrule(l){11-13}
\textbf{Benchmark} & \textbf{Input} & \textbf{Start} & \textbf{\shortstack{Design by\\model}} & \textbf{\shortstack{Departs from\\upstream}} & \textbf{\shortstack{Expected\\behavior from}} & \textbf{\shortstack{Public\\interface}} & \textbf{\shortstack{Items from\\requirements}} & \textbf{\shortstack{Execution\\only}} & \textbf{\shortstack{Capability\\credit}} & \textbf{Lang.} & \textbf{Unit} & \textbf{Tasks} \\
\midrule
\multicolumn{13}{@{}l}{\cellcolor{SRLavender}\textit{Function and class}} \\
HumanEval~\citep{chen2021humaneval} & P & Stub & \no & -- & Human tests & -- & \yes & \yes & -- & 1 & Func. & 164 \\
MBPP~\citep{austin2021mbpp} & P & Empty & \no & -- & Human tests & -- & \yes & \yes & -- & 1 & Func. & 974 \\
APPS~\citep{hendrycks2021apps} & P & Mixed & \no & -- & Human tests & -- & \yes & \yes & -- & 1 & Prog. & 10,000 \\
ClassEval~\citep{du2023classeval} & P\&C & Skel. & \no & -- & Human tests & -- & \yes & \yes & -- & 1 & Class & 100 \\
\multicolumn{13}{@{}l}{\cellcolor{SRLavender}\textit{Issue and feature in an existing repository}} \\
SWE-bench~\citep{jimenez2024swebench} & P\&C & Repo & \no & \no & Upstream & -- & \no & \yes & -- & 1 & Issue & 2,294 \\
SWE-bench M~\citep{yang2024swebenchmultimodal} & P\&C & Repo & \no & \no & Upstream & -- & \no & \yes & -- & 1 & Issue & 619 \\
Multi-SWE-bench~\citep{zan2025multiswebench} & P\&C & Repo & \no & \no & Upstream & -- & \no & \yes & -- & 7 & Issue & 1,632 \\
FEA-Bench~\citep{li2025feabench} & P\&C & Repo & \no & \no & Upstream & -- & \no & \yes & -- & 1 & Feat. & 1,401 \\
SWE-Dev~\citep{du2025swedev} & D\&C & Repo & \no & \no & Upstream & -- & \no & \yes & -- & 1 & Feat. & 500 \\
\multicolumn{13}{@{}l}{\cellcolor{SRLavender}\textit{Repository and project}} \\
Commit0~\citep{zhao2024commit0}$^{a}$ & D\&C & Skel. & \no & \no & Upstream & \no & \no & \yes & \no & 1 & Repo. & 54 \\
ProjectEval~\citep{liu2025projecteval}$^{b}$ & Mixed & Mixed & $\circ$ & -- & Generated & \yes & $\circ$ & \yes & \no & 1 & Proj. & 20 \\
DevEval~\citep{li2025deveval}$^{c}$ & D & Empty & \no & \no & Upstream, human & \no & \no & \yes & \no & 4 & Repo. & 22 \\
RepoCraft~\citep{luo2025rpg}$^{d}$ & P & Empty & \yes & \no & Upstream, LLM-adapted & \no & \no & \no & \no & 1 & Repo. & 6 \\
NL2Repo-Bench~\citep{ding2025nl2repo}$^{e}$ & D & Empty & $\circ$ & \no & Upstream & \no & \no & \yes & \no & 1 & Repo. & 104 \\
Doc2Repo~\citep{chen2026beyondswe} & D & Empty & \yes & \no & Upstream, adapted & \no & $\circ$ & \yes & \no & 1 & Repo. & 50 \\
ProgramBench~\citep{yang2026programbench}$^{f}$ & E\&D & Empty & \yes & \no & Reference program & \yes & \no & \yes & \no & any & Prog. & 200 \\
RepoZero~\citep{zhang2026repozero}$^{g}$ & D & Empty & \yes & \no & Reference program & \yes & \no & \yes & \no & 2 & Scen. & 600 \\
ICAE-Bench~\citep{peng2026icaebench}$^{h}$ & D & Empty & $\circ$ & \no & Upstream, reference & \yes & \no & \yes & \no & 12 & Repo. & 480 \\
E2E-SWE~\citep{ding2026e2eswe}$^{i}$ & D & Empty & \yes & \no & Authored, reference & \yes & $\circ$ & \yes & \no & 11 & Repo. & 186 \\
Zero2Repo~\citep{yang2026zero2repo}$^{j}$ & D & Empty & $\circ$ & \no & Upstream, rewritten & \yes & \yes & \yes & \no & 6 & Repo. & 17 \\
PRDBench~\citep{fu2026prdbench}$^{k}$ & D & Empty & $\circ$ & -- & Generated, judge & \no & \yes & \no & \no & 1 & Proj. & 50 \\
PaperBench~\citep{starace2025paperbench} & D & Empty & \yes & -- & Rubric, judge & -- & \yes & \no & \no & -- & Paper & 20 \\
\midrule
\rowcolor{SRPink}
\textbf{Spec2Repo (ours)}$^{l}$ & D & Empty & \yes & \yes & Requirements & \yes & \yes & \yes & \yes & 5 & Repo. & 150 \\
\bottomrule
\end{tabular}}}
\caption{\textbf{Comparison of Spec2Repo with prior code generation benchmarks.} Under \textbf{Input}, P is a short prompt, docstring, or issue, D is a specification or requirements document, C is code context (a skeleton or existing codebase), and E is a reference binary; under \textbf{Start}, Stub is a function header, Skel.\ is a file layout with signatures, and Repo is an existing repository; and under \textbf{Unit}, Scen.\ is one API-call scenario. \textbf{Design by model} indicates whether the model chooses the internal file layout and architecture; \textbf{Departs from upstream} indicates whether the specification edits upstream behavior so that copying the source project fails the edited test cases; \textbf{Public interface} indicates whether test cases call only the declared public API or CLI; \textbf{Items from requirements} indicates whether every test case is derived from the requirements in the prompt instead of being inherited from an upstream test suite or reference binary; and \textbf{Capability credit} indicates whether the primary metric counts capabilities whose test cases all pass (\protect\yes~yes, \protect\no~no, $\circ$~partial, and --~not applicable; task counts correspond to each benchmark's main evaluation~split).}
\label{tab:app_comparison}
\end{table}
\FloatBarrier

\begingroup\footnotesize
\noindent\textbf{Notes.}
$^{a}$~The input prompt includes the same unit tests that are used to check the correctness of the submission.
$^{b}$~Prompts are short natural language descriptions or code skeletons, and test cases drive the UI or CLI using selectors from the generated code.
$^{c}$~The input document specifies the file layout as well as the class names and function signature and types.
$^{d}$~Evaluates 6 open-source projects through 1,052 function-level and class-level tasks, using a language model to adapt upstream unit tests to the generated code.
$^{e}$~The input document lists the directory layout, function signatures, and import paths of the source repository.
$^{f}$~Checks the correctness of a submission in any programming language against the behavior of a reference program on generated and collected test inputs.
$^{g}$~Prompts the model with API descriptions and four examples to translate a Python library to JavaScript or a C/C++ library to Rust across 1--20 call scenarios, checking whether the generated code produces the same outputs as the source library.
$^{h}$~Starts from an under-specified prompt where a simulated user supplies hidden constraints when queried, and uses the reference solution to construct a set of test cases.
$^{i}$~Human engineers write new unit tests to verify the generated code against a reference repository with language model assistance, and write the specification afterward to cover those test cases.
$^{j}$~Provides a natural language description paired with an interface contract that fixes package names, entry points, argument conventions, and return types with the first 11 tasks taken from open-source projects under anonymized names.
$^{k}$~In the primary setting, the prompt includes a test plan fixing CLI commands and import paths, and a language model judge is used to evaluate the quality of the generated code.
$^{l}$~Combines upstream unit tests rewritten to call only the declared public interface with generated test cases, keeping a test case only when its expected output follows from a stated requirement (Section~\ref{sec:construction}); Doc2Repo denotes the document-to-repository track of BeyondSWE.
\par\endgroup

\subsection{Closest Benchmarks}

\textbf{The input leaves the design open.}
In Commit0 and NL2Repo-Bench together with Doc2Repo, the benchmark evaluates the correctness of the generated code by running the unit tests in the test set of the open-source project.
As a result, their input documents include the module layout or the function signatures that those unit tests import.
In Zero2Repo, the benchmark writes new test cases to check the generated code, yet its interface contract still fixes the package names along with the function signature and types for hundreds of functions from the source repository.
In Spec2Repo, the specification defines only the declared public interface that unit tests in the test suite call, and leaves the internal structure of the code to the~agent.

\textbf{The specification alone defines correct behavior.}
In ProgramBench and RepoZero as well as ICAE-Bench, expected outputs are taken from the behavior of the target reference program, which requires the generated code to match behaviors that are not given in the specification.
In E2E-SWE, unit tests are used to verify the correctness of the generated code against a reference repository.
Many of its tasks ask the agent to reimplement a public standard such as the C standard or POSIX awk, so model performance on the task depends on how much of that standard appeared in the pre-training data.
To tackle this problem, Spec2Repo excludes open-source projects governed by a public standard (Appendix~\ref{app:construction}) and keeps a test case in the test suite only when its expected output follows from a stated requirement.
For well-known software libraries, we also edit the specification so that recalling source code from the training data does not suffice to pass the unit tests (Appendix~\ref{app:audit}).
When a task uses part of a format such as TOML or HTTP/2, the specification states the desired behavior of the target program~directly.

\textbf{Tasks are systems of cooperating components.}
The problems in the dataset are multi-component libraries that expose multiple public views over shared state, with cross-view invariants in the specification and integration test cases labeled with the atomic unit tests they build on.

\textbf{Credit is given per capability.}
In E2E-SWE and Zero2Repo, a problem is considered solved only when the submission passes 100\% of the test cases in the test set, and most other benchmarks for code generation report the fraction of test cases that pass.
Spec2Repo measures model performance on the benchmark using the functional completion rate (FCR), the fraction of capabilities that pass all test~cases.

\section{Benchmark Construction Details}
\label{app:construction}

Before evaluating the ability of language models on the benchmark, we run unit tests to verify that all tasks in the dataset pass our quality checks against the reference solution.

\textbf{Candidate selection.}
To select high-quality tasks from open-source projects on GitHub, we require each candidate repository to satisfy five criteria:
\begin{itemize}
  \item \textbf{Size.} The codebase contains several thousand lines of code in the source repository, so generating code for a complete project requires non-trivial architectural decisions.
  \item \textbf{Multi-component design.} Its functionality is divided across multiple components in the source code, requiring the model to generate code that coordinates responsibilities across~components.
  \item \looseness=-1 \textbf{Multiple views.} It exposes two or more public interfaces over a shared data model, such as a command-line interface and a library API, which give rise to cross-view invariants checked by integration test~cases.
  \item \textbf{Offline tests.} It ships a set of unit tests that runs offline without internet access, providing a starting point for constructing Track~A test~cases.
  \item \textbf{Low memorization risk.} Its desired behavior is not defined by a widely known public standard (such as a standard serialization format or wire protocol), ensuring that model performance on the benchmark reflects reading the specification and not recalling a standard from the pre-training~data.
\end{itemize}

\textbf{Specification structure.}
Each specification is written in the style of user documentation from the perspective of an external user, stating behavioral rules in EARS syntax~\citep{mavin2009ears}.
Every specification in the dataset follows an eight-part layout: a product overview, non-goals, example workflows, domain capability sections, a state model, error handling, cross-view invariants, and a declared public API.
Two parts of this layout determine how we evaluate the correctness of the generated code: the capability sections define the capabilities in the dataset, and the public API section lists the only symbols that unit tests in the test suite may call.
In addition, the cross-view invariants specify the desired behavior of the target program across the public views of the shared data model.
The specification defines the function signature and types along with data types and behavioral invariants while leaving the internal structure of the code, class hierarchies, and helper functions to the agent, and states that the specification alone is the contract for the~task.

\textbf{Writing rules.}
When constructing the dataset, we check the quality of each specification against the rules in Table~\ref{tab:app_spec_rules} before we construct a set of test cases for each problem, returning any document that violates a rule for editing.
These rules support our two principles in Section~\ref{sec:benchmark} by stating each requirement as a triggering condition and the desired behavior of the target program, while excluding internal identifier names, algorithms, and test fixtures from the~specification.

\begin{table}[ht]
\centering
\small
{\renewcommand{\textbf}[1]{{\bfseries #1}}\renewcommand{\arraystretch}{1.15}
\begin{tabular}{@{}p{0.17\linewidth}p{0.77\linewidth}@{}}
\toprule
\textbf{Group} & \textbf{Rule} \\
\midrule
\rowcolor{SRLavender}\multicolumn{2}{@{}l}{\textit{\textbf{What a specification may state}}} \\
Public facts & Module paths, public class and function names, parameter names and value ranges, public attributes of return values, and error conditions with exception types (where a fact is public if a programmer using the installed package can observe it without reading the source code). \\
Excluded & Internal algorithms and data structures, private identifier names, file layout, framework choices, exact error-message strings, and \texttt{repr} formatting. \\
Rules, not instances & Each requirement states the general rule, not a single input--output pair (e.g., ``page numbers start at 1 and form a contiguous range'', not ``\texttt{page\_range == [1, 2, 3]}''). \\
\midrule
\rowcolor{SRLavender}\multicolumn{2}{@{}l}{\textit{\textbf{How a requirement is phrased}}} \\
Verbs & Required behavior uses only \emph{must}, \emph{returns}, and \emph{raises}; vague modal words such as \emph{can}, \emph{may}, \emph{should}, \emph{typically}, and \emph{in most cases} are pruned because they would allow a solution to omit a behavior while still conforming. \\
EARS forms & \emph{The} $\langle$subject$\rangle$ \emph{must} $\langle$response$\rangle$; \emph{When} $\langle$trigger$\rangle$ \ldots; \emph{While} $\langle$state$\rangle$ \ldots; \emph{Where} $\langle$feature$\rangle$ \ldots; \emph{If} $\langle$error condition$\rangle$\emph{, then} \ldots\ \emph{must raise} $\langle$response$\rangle$. \\
Failure paths & Every behavioral rule specifies the outcome when its precondition does not hold. \\
\midrule
\rowcolor{SRLavender}\multicolumn{2}{@{}l}{\textit{\textbf{How a specification is organized}}} \\
Sections & Product overview, non-goals, at least two example workflows, at least two capability sections, state model, error handling, at least five cross-view invariants, and the public~API. \\
Voice & The overview describes the library without mentioning any brand, author, source repository, or version history, with non-goals phrased as design choices and no benchmark~terminology. \\
Interface & The import surface contains only import statements, while the API catalog lists identifier names and roles without implementation signatures. \\
\bottomrule
\end{tabular}}
\caption{\textbf{Rules for writing task specifications.} We return any specification that violates these rules for editing before constructing its test~cases.}
\label{tab:app_spec_rules}
\end{table}

\looseness=-1
\textbf{Track A, upstream tests.}
In Track~A, we start from the unit tests in the test set of the open-source project and remove test cases that access private state or import internal modules in the source code.
We also remove assertions on internal string formatting and rewrite the remaining tests to call only the declared public~interface.

\textbf{Track B, generated tests.}
In Track~B, for capabilities where the rewritten upstream unit tests do not cover all stated requirements, we use the reference solution to generate a set of test cases in an isolated environment.
Each generated test case checks only externally observable outputs and side effects of the target program, ensuring that the test suite does not depend on the internal structure of the reference~solution.

\textbf{Labels.}
For each test case in the test suite, we assign a label indicating whether it is an atomic test of a single requirement or an integration test across components.
Grouping the test cases into the capability sections of the specification ensures that each group checks the desired behavior of the target program for one capability.

\section{Quality Checks}
\label{app:quality}

\textbf{Static checks.}
We run static checks to reject any test case in the test suite that calls a symbol not in the declared public interface, and we verify the correctness of the section tags on every test~case.

\textbf{Dynamic checks.}
We also run unit tests to verify that the reference solution passes 100\% of the test cases in the test suite and that an interface-only stub fails 100\% of the test~cases.

\textbf{Human review.}
Specifications and test cases were drafted with language model assistance and then manually inspected by the authors, where ten authors divided the 150 problems in the dataset (15 problems each) to verify that every task satisfies both principles in Section~\ref{sec:benchmark}.

\textbf{Environment.}
Each problem in the dataset is packaged into an isolated Docker container with the language toolchain installed and with no reference source code present.
To check the correctness of the generated code at evaluation time, we install the third-party packages declared by the submission from a package mirror and run the unit tests in the test suite with internet access~disabled.

\section{Experimental Setup}
\label{app:setup}

\textbf{Prompts.}
In our experiments, we evaluate the performance of all models using the same system prompt and user prompt across all agent scaffolds shown below for a Python task. The natural language prompt to generate a program from a specification differs across the five programming languages only in the packaging instruction shown in Table~\ref{tab:app_packaging}.

\begin{tcolorbox}[appfile, title={System prompt}]
\begin{Verbatim}
You are a senior software engineer implementing a complete python package from its behavioral
specification.
You can execute bash commands in an isolated Linux container. The specification is
/workspace/spec.md.
Read the entire specification FIRST, in slices small enough to avoid output truncation.
Implement ALL source code in /workspace.
Reimplement the target using only the specification. Do not download, install, inspect, copy or
wrap any existing implementation of the target, including registry distributions, cached source,
earlier solutions or upstream code. You may install your own implementation to test it. Only
third-party dependencies permitted by the specification may be used.
The public environment description is /workspace/PUBLIC_ENVIRONMENT.json. Package registries are
reachable during implementation to obtain permitted dependencies. General internet access is
blocked. Assessment will run offline. Follow dependency and version restrictions in the
specification.
Include pyproject.toml (or setup.py) so the package is pip-installable.
Work step by step: read the whole spec, plan, implement, build, and write and run your own
tests. No assessment tests or reference implementation are available.
Every response must include a bash tool call. When finished, submit by running exactly: echo
COMPLETE_TASK_AND_SUBMIT_FINAL_OUTPUT
Tool output longer than 10000 characters is truncated to its first and last 5000 characters.
\end{Verbatim}
\end{tcolorbox}

\begin{tcolorbox}[appfile, title={User prompt}]
\begin{Verbatim}
Implement the complete package described in /workspace/spec.md. Read it with wc -l and
successive sed slices (for example 1,150p, 151,300p) before writing code. Check the public
environment, build and test your implementation, then submit using the completion command.
\end{Verbatim}
\end{tcolorbox}

\begin{table}[ht]
\centering
\small
{\renewcommand{\textbf}[1]{{\bfseries #1}}\renewcommand{\arraystretch}{1.15}
\begin{tabular}{@{}lp{0.82\linewidth}@{}}
\toprule
\textbf{Language} & \textbf{Packaging sentence of the system prompt} \\
\midrule
Python & Include pyproject.toml (or setup.py) so the package is pip-installable. \\
TypeScript & Include package.json with the specified package name and valid public entry points. Ship compiled JavaScript or a working install-time build, as the specification requires. \\
Java & Include a root Maven pom.xml with the specified coordinates, source code and resources. \\
Rust & Include a root Cargo.toml with the specified package name, library and/or binary targets, and required features. \\
Go & Include a root go.mod with the specified module path. Use the real permitted third-party modules instead of local stand-ins. \\
\bottomrule
\end{tabular}}
\caption{\textbf{Language-specific packaging instruction in the system prompt.}}
\label{tab:app_packaging}
\end{table}

\textbf{Scaffolds.}
The configuration of each agent scaffold is shown in Table~\ref{tab:app_config}.
For \texttt{mini-swe-agent}, we evaluate the models using the official release and default prompt templates, where the model interacts with the Docker container through bash commands alone, and the production CLI agents use their built-in file search and code editing tools.
For each problem in the dataset, every run executes in a fresh container that accesses the language model through an API proxy and permitted packages through a registry proxy, with all other network access disabled and no step or cost~limit.

\begin{table}[ht]
\centering
\small
{\renewcommand{\textbf}[1]{{\bfseries #1}}\renewcommand{\arraystretch}{1.15}
\begin{tabular}{@{}p{0.2\linewidth}>{\centering\arraybackslash}p{0.22\linewidth}>{\centering\arraybackslash}p{0.27\linewidth}>{\centering\arraybackslash}p{0.2\linewidth}@{}}
\toprule
 & \textbf{\texttt{mini-swe-agent}} & \textbf{Claude Code} & \textbf{Codex CLI} \\
\midrule
Version & 2.4.6 & 2.1.259 & 0.154.0 \\
Models & all six & all but GPT 5.6 Sol & GPT 5.6 Sol \\
Tools & bash & Bash, Read, Write, Edit, Glob, Grep & shell, file editing \\
Reasoning effort & high & high & high \\
Wall-clock budget & 8 h & 8 h & 8 h \\
Max output tokens & 32,768 & default & default \\
Tool output & first and last 5,000 characters & default & default \\
Step and cost limit & none & none & none \\
\bottomrule
\end{tabular}}
\caption{\textbf{Scaffold configurations.} We set reasoning effort to high for all models, with Claude Opus 5 also using adaptive thinking.}
\label{tab:app_config}
\end{table}

\section{Measures Against Recall and Copying}
\label{app:audit}

When evaluating language models on benchmarks derived from open-source projects on GitHub, a common concern is that publicly available source code from those repositories appeared in the pre-training data, allowing models to pass unit tests by recalling memorized code.
\looseness=-1
We take two steps when constructing the dataset to ensure that model performance on the benchmark reflects solving each task from its specification~alone.

\textbf{Project selection.}
In the first step, we exclude software libraries whose core behavior is defined by a widely known public standard (Appendix~\ref{app:construction}), so that the model must generate code from a natural language specification and cannot rely on prior knowledge from the training~data.

\textbf{Specification mutation.}
In the second step, for problems in the dataset derived from well-known open-source projects, we edit the specification to depart from the upstream behavior in several places before evaluating any models on the benchmark.
Each change is written in the same EARS style as the rest of the specification, and we refer to the unit tests in the test suite that check these edited rules as mutated test cases.
We then patch the reference solution to match the specification and run unit tests to verify that the reference solution passes all test cases, while the original upstream library fails those edited unit tests.
For example, on the \texttt{agate} task, our specification requires sorting to place null values last in both ascending and descending order, while the original \texttt{agate} library places null values first in descending order.
As a result, the two test cases in the test suite that check this ordering fail on the upstream library and pass on our patched reference solution, confirming that recalling source code from the training data does not suffice to pass the test~cases.

\section{Additional Results}
\label{app:results}

The figures and tables in this section complement Section~\ref{sec:experiments}, using all 1,800 evaluation runs from our main experiments on the benchmark.

\begin{figure}[ht]
\centering
\includegraphics[width=\linewidth]{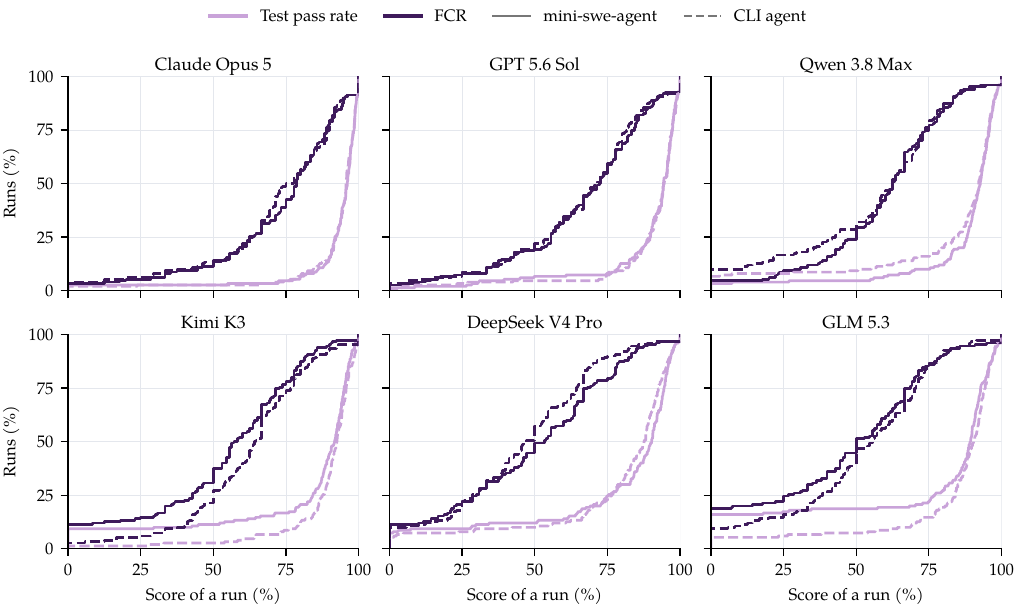}
\caption{\textbf{Cumulative distributions of test pass rate and FCR across runs.} Each curve plots the fraction of the 150 runs for one configuration (vertical axis) that achieve a score less than or equal to the value on the horizontal axis (solid lines show \texttt{mini-swe-agent} and dashed lines show the CLI~agent).}
\label{fig:app_cdf}
\end{figure}

\textbf{Pass rate and FCR separate in every run, not only on average.}
Figure~\ref{fig:app_cdf} shows the per-run cumulative distributions behind the averages in Figure~\ref{fig:teaser}.
For all six language models, the test pass-rate curves stay near zero until the right edge because most runs pass a large fraction of the test cases in the test suite, with the median run passing between 89\% and 96\% of the test cases depending on the model.
The FCR curves, by comparison, rise across the entire range, with medians between 50\% and 78\%.
The best-performing model, Claude Opus 5, shows this gap most clearly: 84\% of its runs pass at least 90\% of the test cases in the test suite, yet only 24\% of its runs solve at least 90\% of the capabilities in the~dataset.

\begin{table}[ht]
\centering
\small
{\renewcommand{\textbf}[1]{{\bfseries #1}}\renewcommand{\arraystretch}{1.1}
\begin{tabular}{@{}lcccc@{}}
\toprule
 & \multicolumn{2}{c}{\cellcolor{SRLavender}\textit{\textbf{mini-swe-agent}}} & \multicolumn{2}{c}{\cellcolor{SRLavender}\textit{\textbf{CLI agent}}} \\
\cmidrule(lr){2-3}\cmidrule(lr){4-5}
\textbf{Model} & FCR (95\% CI) & Rank & FCR (95\% CI) & Rank \\
\midrule
\makebox[1.3em][c]{\raisebox{-0.2em}{\includegraphics[height=1.05em]{assets/logos/claude-color.png}}}\hspace{0.45em}Claude Opus 5 & 73.2 (69.5--76.8) & 1--2 & 72.0 (68.3--75.7) & 1--2 \\
\makebox[1.3em][c]{\raisebox{-0.2em}{\includegraphics[height=1.05em]{assets/logos/openai.png}}}\hspace{0.45em}GPT 5.6 Sol & 66.6 (62.8--70.4) & 3--4 & 66.0 (62.1--69.8) & 3--4 \\
\makebox[1.3em][c]{\raisebox{-0.2em}{\includegraphics[height=1.05em]{assets/logos/qwen-color.png}}}\hspace{0.45em}Qwen 3.8 Max & 59.7 (56.2--63.2) & 5--7 & 56.1 (51.8--60.3) & 6--9 \\
\makebox[1.3em][c]{\raisebox{-0.2em}{\includegraphics[height=1.05em]{assets/logos/kimi.png}}}\hspace{0.45em}Kimi K3 & 54.3 (50.1--58.5) & 7--9 & 62.0 (58.6--65.4) & 5--6 \\
\makebox[1.3em][c]{\raisebox{-0.2em}{\includegraphics[height=1.05em]{assets/logos/deepseek-color.png}}}\hspace{0.45em}DeepSeek V4 Pro & 49.4 (45.0--53.7) & 9--11 & 46.0 (42.1--50.1) & 11--12 \\
\makebox[1.3em][c]{\raisebox{-0.2em}{\includegraphics[height=1.05em]{assets/logos/zai-glm.png}}}\hspace{0.45em}GLM 5.3 & 46.8 (42.2--51.5) & 10--12 & 51.8 (47.7--55.9) & 8--10 \\
\bottomrule
\end{tabular}}
\caption{\textbf{Bootstrap confidence intervals for the configuration ranking.} We report overall FCR (\%) across the 150 tasks together with its 95\% confidence interval from 10,000 bootstrap resamples of the tasks, alongside the range of ranks among the twelve configurations that holds across 95\% of the resamples.}
\label{tab:app_rank}
\end{table}

\textbf{The ranking separates models more firmly than scaffolds.}
Because we evaluate each model configuration once on each problem in the dataset, the bootstrap intervals in Table~\ref{tab:app_rank} measure variability across the 150 tasks in the benchmark.
Averaged across both agent scaffolds, Claude Opus 5 outperforms GPT 5.6 Sol, GPT 5.6 Sol outperforms Kimi K3 and Qwen 3.8 Max, and those two models outperform GLM 5.3 and DeepSeek V4 Pro, each step with $p\le0.001$ under a paired permutation test across tasks.
Kimi K3 and Qwen 3.8 Max cannot be distinguished statistically, nor can GLM 5.3 and DeepSeek V4 Pro.
The choice of agent scaffold affects model performance on the benchmark for three of the models for Kimi K3, GLM 5.3, and DeepSeek V4 Pro at $p<0.05$ and not for the other~three.

\begin{figure}[p]
\centering
\includegraphics[width=\linewidth,height=0.86\textheight,keepaspectratio]{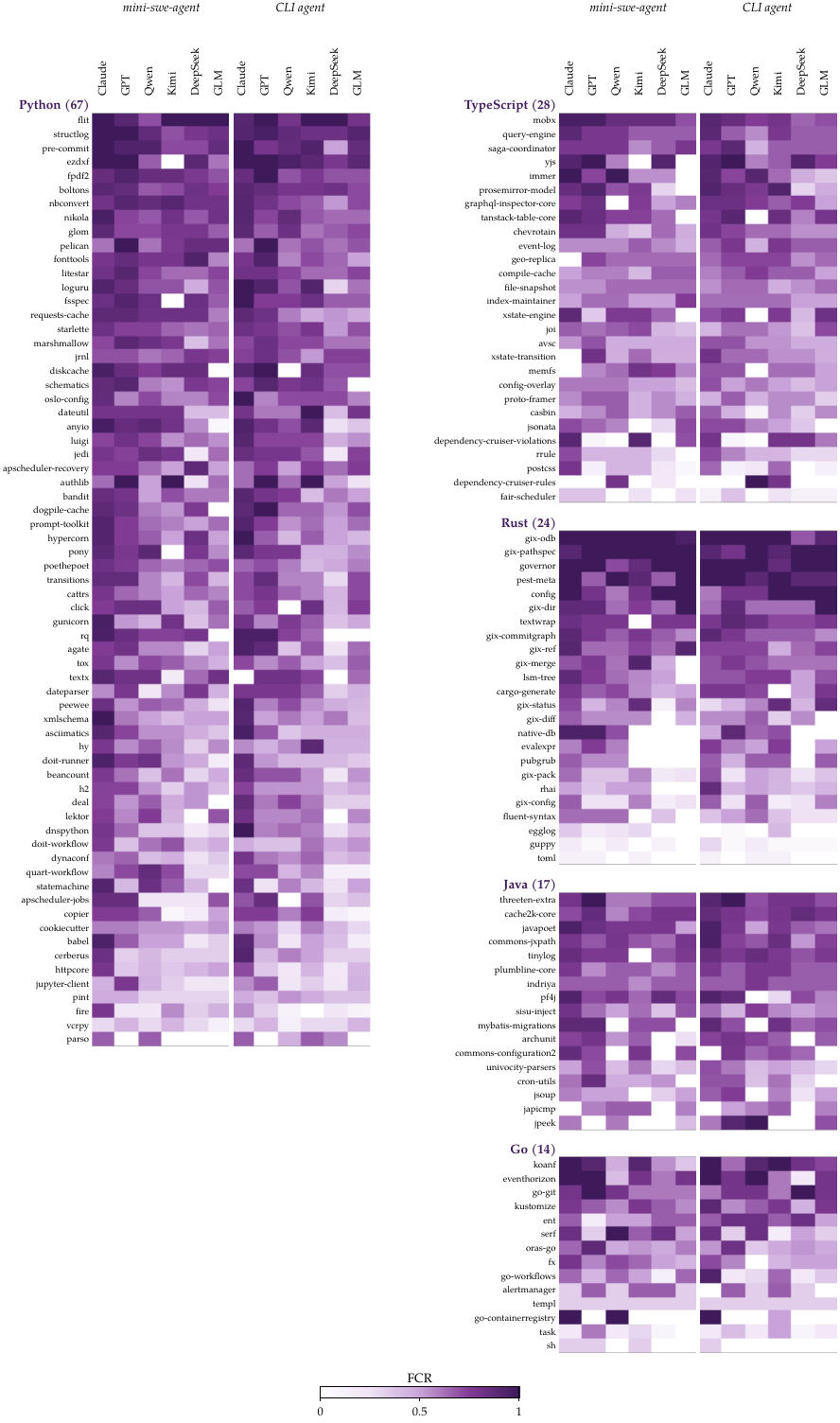}
\caption{\textbf{FCR of all twelve configurations across the 150 problems.} Rows correspond to problems (grouped by programming language and sorted by mean FCR within each language), and columns correspond to the six models under \texttt{mini-swe-agent} (left) and the CLI agent (right), white cells indicate 0\% FCR and the darkest cells indicate 100\%~FCR.}
\label{fig:app_heatmap}
\end{figure}

\textbf{Configurations deliver part of almost every task and all of very few.}
Figure~\ref{fig:app_heatmap} shows the outcome of each of the 1,800 runs across the dataset.
In 87\% of the cells, a model configuration is able to solve a subset of the capabilities in a task and misses the rest, while only 5\% solve every capability in the specification.
Only 32 of the 150 problems in the dataset are solved by at least one configuration, so the best-performing models differ from the weakest models mainly in what fraction of the capabilities in each task they are able to~solve.

\begin{table}[ht]
\centering
\small
{\renewcommand{\textbf}[1]{{\bfseries #1}}\renewcommand{\arraystretch}{1.1}
\begin{tabular}{@{}lcccccccccc@{}}
\toprule
 & \multicolumn{2}{c}{\textbf{Python}} & \multicolumn{2}{c}{\textbf{TypeScript}} & \multicolumn{2}{c}{\textbf{Rust}} & \multicolumn{2}{c}{\textbf{Java}} & \multicolumn{2}{c}{\textbf{Go}} \\
\cmidrule(lr){2-3}\cmidrule(lr){4-5}\cmidrule(lr){6-7}\cmidrule(lr){8-9}\cmidrule(lr){10-11}
\textbf{Model} & Pass & FCR & Pass & FCR & Pass & FCR & Pass & FCR & Pass & FCR \\
\midrule
\multicolumn{11}{c}{\cellcolor{SRLavender}\textit{\textbf{mini-swe-agent}}} \\
\midrule
\makebox[1.3em][c]{\raisebox{-0.2em}{\includegraphics[height=1.05em]{assets/logos/claude-color.png}}}\hspace{0.45em}Claude Opus 5 & 95.2 & 80.4 & 83.8 & 61.1 & 92.8 & 72.5 & 90.2 & 70.9 & 92.9 & 66.8 \\
\makebox[1.3em][c]{\raisebox{-0.2em}{\includegraphics[height=1.05em]{assets/logos/openai.png}}}\hspace{0.45em}GPT 5.6 Sol & 92.7 & 71.9 & 90.4 & 61.6 & 86.6 & 62.2 & 89.8 & 69.0 & 68.1 & 56.4 \\
\makebox[1.3em][c]{\raisebox{-0.2em}{\includegraphics[height=1.05em]{assets/logos/qwen-color.png}}}\hspace{0.45em}Qwen 3.8 Max & 89.5 & 63.8 & 84.3 & 57.3 & 86.7 & 58.8 & 82.9 & 54.6 & 82.1 & 52.9 \\
\makebox[1.3em][c]{\raisebox{-0.2em}{\includegraphics[height=1.05em]{assets/logos/kimi.png}}}\hspace{0.45em}Kimi K3 & 82.8 & 56.1 & 86.0 & 53.1 & 70.5 & 51.3 & 76.2 & 53.8 & 81.6 & 54.0 \\
\makebox[1.3em][c]{\raisebox{-0.2em}{\includegraphics[height=1.05em]{assets/logos/deepseek-color.png}}}\hspace{0.45em}DeepSeek V4 Pro & 83.2 & 54.0 & 88.0 & 50.2 & 61.4 & 40.7 & 71.1 & 46.6 & 70.1 & 43.8 \\
\makebox[1.3em][c]{\raisebox{-0.2em}{\includegraphics[height=1.05em]{assets/logos/zai-glm.png}}}\hspace{0.45em}GLM 5.3 & 79.9 & 50.2 & 70.7 & 40.8 & 54.5 & 42.5 & 78.9 & 53.8 & 74.6 & 41.5 \\
\midrule
\multicolumn{11}{c}{\cellcolor{SRLavender}\textit{\textbf{CLI agent}}} \\
\midrule
\makebox[1.3em][c]{\raisebox{-0.2em}{\includegraphics[height=1.05em]{assets/logos/claude-color.png}}}\hspace{0.45em}Claude Opus 5 & 93.9 & 78.9 & 94.0 & 67.7 & 89.0 & 64.2 & 85.4 & 69.2 & 91.5 & 64.5 \\
\makebox[1.3em][c]{\raisebox{-0.2em}{\includegraphics[height=1.05em]{assets/logos/openai.png}}}\hspace{0.45em}GPT 5.6 Sol & 92.7 & 70.5 & 91.0 & 63.5 & 84.2 & 60.6 & 94.7 & 73.1 & 72.8 & 49.8 \\
\makebox[1.3em][c]{\raisebox{-0.2em}{\includegraphics[height=1.05em]{assets/logos/qwen-color.png}}}\hspace{0.45em}Qwen 3.8 Max & 84.8 & 58.2 & 79.0 & 49.1 & 87.9 & 64.0 & 77.4 & 55.8 & 71.6 & 46.8 \\
\makebox[1.3em][c]{\raisebox{-0.2em}{\includegraphics[height=1.05em]{assets/logos/kimi.png}}}\hspace{0.45em}Kimi K3 & 89.3 & 64.3 & 93.5 & 63.9 & 85.3 & 57.9 & 85.5 & 63.7 & 85.1 & 52.5 \\
\makebox[1.3em][c]{\raisebox{-0.2em}{\includegraphics[height=1.05em]{assets/logos/deepseek-color.png}}}\hspace{0.45em}DeepSeek V4 Pro & 79.0 & 45.0 & 89.4 & 49.1 & 68.2 & 45.8 & 75.8 & 49.0 & 71.4 & 41.5 \\
\makebox[1.3em][c]{\raisebox{-0.2em}{\includegraphics[height=1.05em]{assets/logos/zai-glm.png}}}\hspace{0.45em}GLM 5.3 & 84.1 & 52.1 & 87.5 & 49.6 & 75.6 & 56.9 & 82.5 & 56.0 & 80.8 & 41.4 \\
\midrule
\rowcolor{SRPink}All configurations & \textbf{87.3} & \textbf{62.1} & \textbf{86.5} & \textbf{55.6} & \textbf{78.6} & \textbf{56.4} & \textbf{82.5} & \textbf{59.6} & \textbf{78.5} & \textbf{51.0} \\
\bottomrule
\end{tabular}}
\caption{\textbf{Test pass rate and FCR (\%) by programming language.} Each cell averages the runs of a single configuration across the tasks in that language (67 Python, 28 TypeScript, 24 Rust, 17 Java, and 14 Go tasks), while the bottom row pools all twelve configurations together.}
\label{tab:app_language}
\end{table}

\textbf{The gap holds in every language.}
Table~\ref{tab:app_language} breaks the results of Table~\ref{tab:leaderboard} down for each programming language by reporting the percentage of test cases that pass alongside FCR.
For all models on the benchmark across all five programming languages, we find that FCR is much lower than the fraction of passing test cases, with the gap ranging from 22 percentage points on Rust problems to 31 percentage points on TypeScript~problems.

\begin{figure}[ht]
\centering
\includegraphics[width=0.82\linewidth]{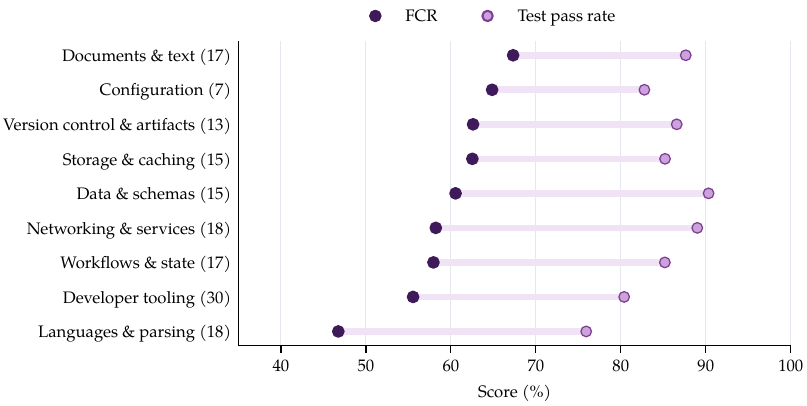}
\caption{\textbf{Test pass rate and FCR across application domains.} Each row pools the runs of all twelve configurations on the problems in one domain (with problem counts in parentheses, using the domains from Figure~\ref{fig:task_dist}a).}
\label{fig:app_domain}
\end{figure}

\textbf{The gap holds in every domain.}
As shown in Figure~\ref{fig:app_domain}, we also observe that FCR is 18 to 30 percentage points lower than the test pass rate in each of the nine application domains in the dataset.
Languages and parsing, where tasks require building grammars, interpreters, and compilers from a specification, is the most challenging domain for code generation~models.

\begin{figure}[ht]
\centering
\includegraphics[width=\linewidth]{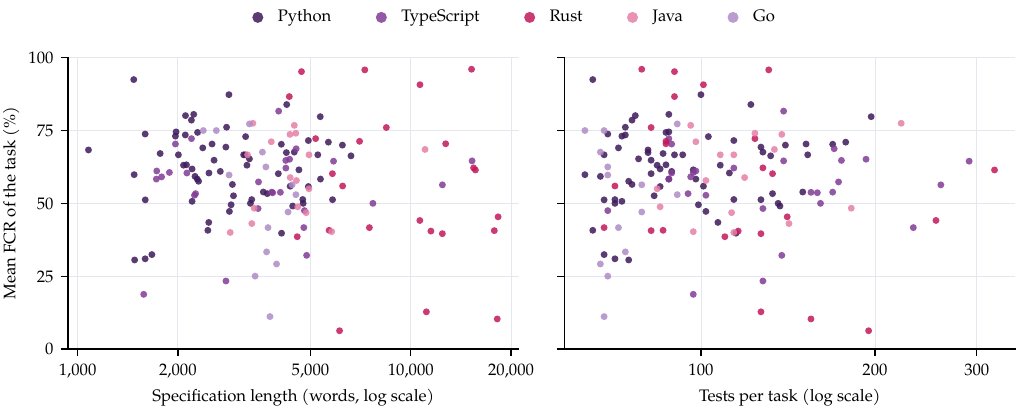}
\caption{\textbf{Problem difficulty against problem size.} Each point represents one problem in Spec2Repo, plotting its mean FCR across the twelve configurations against specification word count (left) and the number of test cases~(right).}
\label{fig:app_size}
\end{figure}

\textbf{Difficulty does not follow size.}
For tasks of similar specification length or a similar number of test cases in the test suite, mean FCR spans almost the entire range in Figure~\ref{fig:app_size}, so the longest specifications and largest test suites are not the most difficult.
\looseness=-1
We find that model performance on the task depends on the desired behavior of the target program stated in the specification, and not on the number of words or test cases it~contains.

\begin{figure}[ht]
\centering
\includegraphics[width=\linewidth]{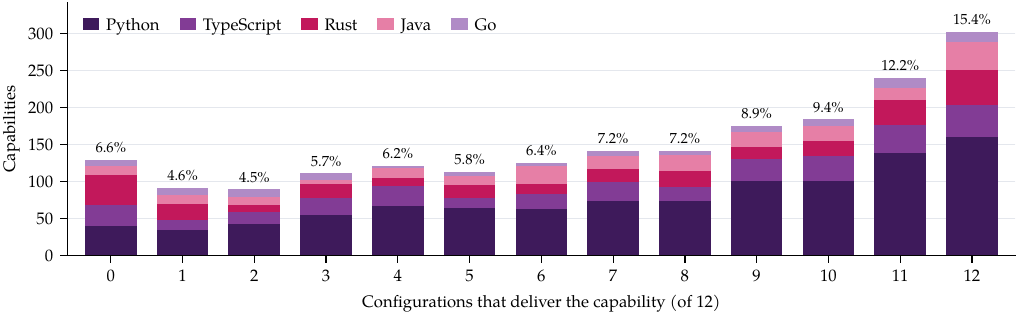}
\caption{\textbf{Number of configurations solving each capability.} Across the 1,962 capabilities in the dataset, each bar counts how many capabilities are solved by a given number of the twelve configurations, stacked by programming language (a capability is solved in a run when all of its test cases pass, and runs that fail to build solve~none).}
\label{fig:app_capspread}
\end{figure}

\textbf{Capabilities span the full range of difficulty.}
Across the 1,962 capabilities in the dataset, 15.4\% are solved by all twelve configurations and 6.6\% are not solved by any of the configurations, while the remaining 78\% are solved by a subset of the models (Figure~\ref{fig:app_capspread}).
The benchmark therefore separates the performance of code generation models at the level of individual capabilities in the specification, and not only at the level of complete~repositories.

\begin{table}[ht]
\centering
\small
{\renewcommand{\textbf}[1]{{\bfseries #1}}\renewcommand{\arraystretch}{1.1}
\begin{tabular}{@{}lccccc>{\columncolor{SRPink}[\tabcolsep][0pt]}c@{}}
\toprule
\textbf{Reason} & \textbf{Python} & \textbf{TypeScript} & \textbf{Rust} & \textbf{Java} & \textbf{Go} & \textbf{Total} \\
\midrule
Public interface does not match the specification & -- & -- & 21 & 14 & 1 & 36 \\
A declared package or module is missing & 11 & 7 & 4 & 1 & -- & 23 \\
A declared symbol is missing & -- & -- & 3 & 8 & 2 & 13 \\
Depends on the target library itself & -- & 7 & -- & -- & -- & 7 \\
Hangs the test run & -- & -- & 5 & 1 & -- & 6 \\
No buildable or installable project & -- & 3 & 2 & -- & -- & 5 \\
Crashes the test session & 1 & -- & -- & -- & -- & 1 \\
\midrule
\textbf{All zero-score runs} & 12 & 17 & 35 & 24 & 3 & 91 \\
Runs & 804 & 336 & 288 & 204 & 168 & 1,800 \\
\bottomrule
\end{tabular}}
\caption{\textbf{Breakdown of runs earning zero credit.} We group the 91 runs that score 0 (because the submission cannot be evaluated) by failure cause and programming language across all twelve configurations; mismatches against the declared public interface are the primary cause and occur almost entirely in Rust and Java, where a type or signature that departs from the specification prevents the test suite from~compiling.}
\label{tab:app_zero}
\end{table}

\textbf{Submissions that earn nothing mostly mismatch the declared interface.}
Across all 1,800 runs, 91 submissions score 0\% because the generated code cannot be executed against the unit tests in the test suite (Table~\ref{tab:app_zero}).
Rust and Java tasks account for 59 of these 91 runs, and in both programming languages the most common cause is a public interface in the generated code that departs from the specification, such as a function signature and types that the unit tests fail to compile against.
Generating source code whose public symbols match the declared interface in the specification is therefore an essential part of the~task.

\begin{figure}[ht]
\centering
\includegraphics[width=\linewidth]{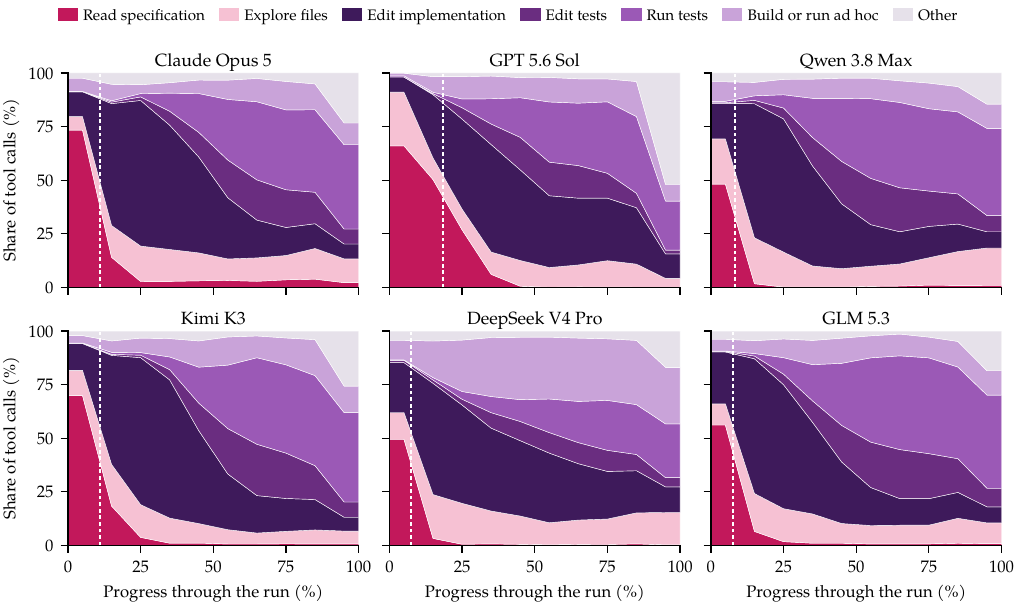}
\caption{\textbf{Breakdown of tool calls over the course of a run.} We divide each run into ten equal bins by tool-call index and plot the fraction of calls in each bin belonging to each category from Figure~\ref{fig:commands}, averaged across each model's runs under both scaffolds (the vertical dashed line marks the median point where a run first edits implementation~code).}
\label{fig:app_progress}
\end{figure}

\textbf{Agents settle their reading of the specification early.}
As shown in Figure~\ref{fig:app_progress}, reading the specification dominates only the first tenth of a run across all six language models, and the median run first edits source code after 7\% to 19\% of its tool calls.
From that point on, agents generate code and run their own unit tests, while the fraction of tool calls that return to read the specification remains small for the rest of the run.
The unit tests that agents write and execute in the second half of a run therefore check the correctness of the generated code under a reading of the specification formed near the beginning of the run~(Section~\ref{sec:trajectory}).

\begin{table}[ht]
\centering
\small
{\renewcommand{\textbf}[1]{{\bfseries #1}}\renewcommand{\arraystretch}{1.1}
\begin{tabular}{@{}lcccccccc@{}}
\toprule
 & \multicolumn{4}{c}{\cellcolor{SRLavender}\textit{\textbf{mini-swe-agent}}} & \multicolumn{4}{c}{\cellcolor{SRLavender}\textit{\textbf{CLI agent}}} \\
\cmidrule(lr){2-5}\cmidrule(lr){6-9}
\textbf{Model} & FCR & Cost (\$) & Tokens (M) & Calls & FCR & Cost (\$) & Tokens (M) & Calls \\
\midrule
\makebox[1.3em][c]{\raisebox{-0.2em}{\includegraphics[height=1.05em]{assets/logos/claude-color.png}}}\hspace{0.45em}Claude Opus 5 & 73.2 & 11.20 & 6.6 & 60 & 72.0 & 8.95 & 5.5 & 65.5 \\
\makebox[1.3em][c]{\raisebox{-0.2em}{\includegraphics[height=1.05em]{assets/logos/openai.png}}}\hspace{0.45em}GPT 5.6 Sol & 66.6 & 1.08 & 0.7 & 25 & 66.0 & 1.50 & 1.2 & 29.5 \\
\makebox[1.3em][c]{\raisebox{-0.2em}{\includegraphics[height=1.05em]{assets/logos/qwen-color.png}}}\hspace{0.45em}Qwen 3.8 Max & 59.7 & 13.02 & 27.1 & 130 & 56.1 & 8.50 & 13.3 & 109 \\
\makebox[1.3em][c]{\raisebox{-0.2em}{\includegraphics[height=1.05em]{assets/logos/kimi.png}}}\hspace{0.45em}Kimi K3 & 54.3 & 2.41 & 2.9 & 49 & 62.0 & 5.70 & 6.7 & 83.5 \\
\makebox[1.3em][c]{\raisebox{-0.2em}{\includegraphics[height=1.05em]{assets/logos/deepseek-color.png}}}\hspace{0.45em}DeepSeek V4 Pro & 49.4 & 1.75 & 17.0 & 142.5 & 46.0 & 1.60 & 11.0 & 100.5 \\
\makebox[1.3em][c]{\raisebox{-0.2em}{\includegraphics[height=1.05em]{assets/logos/zai-glm.png}}}\hspace{0.45em}GLM 5.3 & 46.8 & 2.60 & 7.6 & 86 & 51.8 & 3.25 & 9.4 & 96 \\
\bottomrule
\end{tabular}}
\caption{\textbf{Per-run cost and token statistics.} We report overall FCR across the 150 tasks alongside the per-run median of API cost (computed at each provider's list price with prompt caching) and total tokens processed (input and output combined), as well as the median number of API calls plotted in Figure~\ref{fig:efficiency}.}
\label{tab:app_cost}
\end{table}

\textbf{Cost of a run.}
Table~\ref{tab:app_cost} summarizes the median per-run values shown in Figure~\ref{fig:efficiency}.

\section{How Missed Capabilities Fail}
\label{app:failure}

To analyze the types of errors in the generated code in Section~\ref{sec:failure}, we randomly sampled 1,000 of the 8,114 failed capabilities across all 1,800 runs and selected one failing test case in the test suite from each sampled capability.
For each failure in this sample, we mapped the test case to the stated requirement in the specification and to the lines of code in the submission that should implement that behavior.
Whenever reading the source code alone did not make the cause of the error clear, we executed the generated code on a copy of the submission.
We then assigned each failure one error type as shown in Table~\ref{tab:app_failure_types}, the category of requirement checked by the unit test, and a label indicating whether the unit tests written by the model exercised that~requirement.
Across the 1,000 sampled failures, 948 failures are attributable to the generated code in the submission.
In the remaining 52 cases in our sample, either the specification does not state the expected output unambiguously (21 cases) or the cause lies outside the generated code, as in a test case that does not reproduce (31~cases).

\begin{table}[ht]
\centering
\small
{\renewcommand{\textbf}[1]{{\bfseries #1}}\renewcommand{\arraystretch}{1.1}
\begin{tabular}{@{}l p{0.52\linewidth} r r@{}}
\toprule
\textbf{Type} & \textbf{What happens} & \textbf{Count} & \textbf{Share (\%)} \\
\midrule
Wrong value & A code path exists in the submission and returns an incorrect value, format, or content & 392 & 41.4 \\
Wrong state & A code path exists and leaves state, ordering, or cross-view agreement incorrect & 133 & 14.0 \\
Wrong error & A code path exists and raises the wrong error (or raises an error when it should not) & 115 & 12.1 \\
Crash & A code path exists and terminates with an unhandled exception & 38 & 4.0 \\
\textit{Code exists but is wrong} & & \textit{678} & \textit{71.5} \\
\midrule
Not implemented & The public interface exists, but no code in the submission handles the stated condition & 215 & 22.7 \\
Missing interface & A symbol, parameter, or export called by the test does not exist in the submission & 55 & 5.8 \\
\bottomrule
\end{tabular}}
\caption{\textbf{Breakdown of failure types across the 948 attributable failures.} Shares are percentages of the 948 failures, where the first four rows are cases in which code for the requirement exists in the submission but produces an incorrect~result.}
\label{tab:app_failure_types}
\end{table}

\textbf{Most failures come from code that exists.}
In 71.5\% of the 948 attributable failures in our sample, we find that the submission contains source code for the requirement that fails to produce the correct output for a given input, most often in the value that the function returns (Table~\ref{tab:app_failure_types}).
In Qwen 3.8 Max on \texttt{dogpile-cache}, the model is able to generate code that pairs the keys of a multi-key cache with the function arguments after removing the instance argument from one list and not the other, so every argument after the first is cached under the wrong key.
On \texttt{apscheduler-jobs}, the generated code from Claude Opus 5 counts a job as running a second time when an expired lease is claimed again, so releasing the job leaves one job marked as running when the desired behavior of the target program requires zero.
Similarly, on \texttt{gix-pack}, Claude Opus 5 enforces the allocation limit yet reports it with an error string different from the desired behavior of the software, and on \texttt{indriya}, Kimi K3 converts a decimal with an extreme exponent through an exact power of ten and crashes before returning the correct output.
Incorrect source code accounts for the vast majority of failures for all models on the benchmark, ranging from 64\% for GPT 5.6 Sol to 78\% for GLM 5.3.
In the remaining problems in our sample, we observe that 22.7\% of the failures occur because no source code in the submission checks the correctness of the input condition. On the \texttt{jrnl} problem in the dataset, for instance, the generated code from GPT 5.6 Sol accepts color names in the configuration without checking their validity, so the error required by the behavior of the target program is never raised.
\looseness=-1
Missing symbols in the public interface are rare overall (5.8\%) and increase with the fraction of test cases that fail, from 4.1\% when a capability misses 1 or 2 test cases in the test suite to 18.0\% when the submission fails to pass any of the unit~tests.

\begin{table}[ht]
\centering
\small
{\renewcommand{\textbf}[1]{{\bfseries #1}}\renewcommand{\arraystretch}{1.1}
\begin{tabular}{@{}l r r r r@{}}
\toprule
\textbf{Requirement} & \textbf{Failures} & \textbf{Not implemented (\%)} & \textbf{Code wrong (\%)} & \textbf{Missing interface (\%)} \\
\midrule
\textit{Edge cases} & \textit{284} & \textit{31.3} & \textit{68.0} & \textit{0.7} \\
\quad Invalid input or error condition & 171 & 38.0 & 60.8 & 1.2 \\
\quad Boundary value & 113 & 21.2 & 78.8 & 0.0 \\
Option or configuration & 77 & 29.9 & 55.8 & 14.3 \\
Normal behavior & 277 & 23.1 & 65.3 & 11.6 \\
State across operations & 163 & 18.4 & 81.0 & 0.6 \\
Consistency across views & 87 & 8.0 & 87.4 & 4.6 \\
Output format & 60 & 3.3 & 88.3 & 8.3 \\
\midrule
All & 948 & 22.7 & 71.5 & 5.8 \\
\bottomrule
\end{tabular}}
\caption{\textbf{Breakdown of failure modes by requirement category.} For each category of requirement, we report the total number of attributable failures and the percentage of those failures caused by unimplemented conditions, buggy code, or missing public~symbols.}
\label{tab:app_failure_kinds}
\end{table}

\textbf{Edge cases make up the largest share of unhandled conditions.}
As shown in Table~\ref{tab:app_failure_kinds}, the category of requirement in the specification determines whether a failure is caused by missing source code or incorrect behavior of the generated code.
Invalid inputs and error conditions together with boundary values make up 30.0\% of all failures in our sample, yet they account for a large fraction (41.4\%) of the problems in the dataset where no source code in the submission handles the condition.
Among these edge-case requirements, we find that malformed inputs and exception paths are left unimplemented most often at 38.0\% of their failures, compared to 21.2\% for boundary values.
Consistency across public views and output formatting are almost never left unimplemented at 8.0\% and 3.3\%, because language models are able to generate code for those requirements in the specification yet fail to produce the correct~outputs.

\textbf{At the hand-offs, the code exists and is wrong.}
Integration test cases in the test suite account for 51.4\% of the 948 attributable failures in our sample.
Across these multi-component test cases, the code for the requirement exists in the submission but is wrong in 67.6\% of cases, and the failing requirement involves state carried across operations or agreement between public views in 35.3\% of cases, compared to 16.7\% for atomic unit tests.
The component hand-offs analyzed in Section~\ref{sec:pass} therefore fail mostly in source code that the model generated to connect the components, yet implemented~incorrectly.

\textbf{The agents' own tests rarely catch these failures.}
In 31.5\% of the attributable failures in our sample, the unit tests written by the model call into the failing requirement.
Even so, in 200 of these 299 cases, the unit test written by the model checks for the same wrong output produced by the generated code, so passing the unit tests confirms the~error.

\textbf{The form of a requirement does not predict its delivery.}
Within the same task and for the same number of test cases in the test suite, models are able to solve capabilities at roughly the same rate whether or not their requirements reference the state model, error handling, or cross-view invariants.
Model performance on the capability is also similar when requirements include exceptions, negations, default values, or ordering rules, and when they are formatted as tables or written with explicit EARS keywords.
The only exception is explicitness: capabilities whose section in the specification names more of the symbols in the public interface are solved 2.3 percentage points more often than other capabilities in the task with the same number of~tests.

\section{Case Studies}
\label{app:case}

In this appendix, we analyze the types of errors in the generated code across six failed runs from four language models and all three agent scaffolds.
For each run, we quote the stated requirement in the specification, locate the cause of the error in the source code of the submission, and construct a minimal test case on which the specification and the generated code disagree.
We execute that test case against both the submission and the reference solution, and examine why the unit tests written by the model failed to detect the error.
Each of these six case studies illustrates a capability in the dataset that fails on only 1 or 2 unit tests even when all underlying atomic test cases pass, matching the pattern analyzed in Section~\ref{sec:pass}.

\subsection{From Near-Complete to Complete}
\label{app:case_overview}

The results in Table~\ref{tab:app_nearmiss} show, for each model and agent configuration, the number of runs that pass at least 95\% of the test cases in the test suite alongside the number of those runs that solve all capabilities in the specification.
Across all models on the benchmark, a large fraction of the runs that pass 95\% of the test cases still leave at least one capability undelivered.
When we pool all twelve configurations together, 611 runs pass at least 95\% of the unit tests in the test suite, yet only 92 of those runs resolve the task.
In the remaining 519 runs (84.9\%), the generated code fails to solve at least one capability due to a small number of failing test cases counted across individual runs, one per task and configuration.

\begin{table}[ht]
\centering
\small
{\renewcommand{\textbf}[1]{{\bfseries #1}}\renewcommand{\arraystretch}{1.08}\setlength{\tabcolsep}{5pt}
\begin{tabular}{@{}l rrrr c rrrr@{}}
\toprule
 & \multicolumn{4}{c}{\cellcolor{SRLavender}\textit{\textbf{mini-swe-agent}}} & & \multicolumn{4}{c}{\cellcolor{SRLavender}\textit{\textbf{CLI agent}}} \\
\cmidrule(lr){2-5}\cmidrule(lr){7-10}
\textbf{Model} & \textbf{FCR} & \textbf{$\geq$95\%} & \textbf{Res.} & \textbf{Unres.\ share} & & \textbf{FCR} & \textbf{$\geq$95\%} & \textbf{Res.} & \textbf{Unres.\ share} \\
\midrule
Claude Opus 5 & 73.2 & 89 & 13 & 85.4 & & 72.0 & 88 & 13 & 85.2 \\
GPT 5.6 Sol & 66.6 & 71 & 11 & 84.5 & & 66.0 & 72 & 12 & 83.3 \\
Qwen 3.8 Max & 59.7 & 46 & 6 & 87.0 & & 56.1 & 43 & 6 & 86.0 \\
Kimi K3 & 54.3 & 38 & 4 & 89.5 & & 62.0 & 47 & 7 & 85.1 \\
DeepSeek V4 Pro & 49.4 & 33 & 5 & 84.8 & & 46.0 & 24 & 5 & 79.2 \\
GLM 5.3 & 46.8 & 29 & 6 & 79.3 & & 51.8 & 31 & 4 & 87.1 \\
\bottomrule
\end{tabular}}
\caption{\textbf{Near-complete runs rarely deliver every capability.} For each configuration, we report overall FCR (\%), the number of runs passing at least 95\% of their hidden tests ($\geq$95\%), the number of resolved runs (Res., all of which fall within the $\geq$95\% subset), and the percentage of $\geq$95\% runs that remain unresolved.}
\label{tab:app_nearmiss}
\end{table}

The six case studies summarized in Table~\ref{tab:app_case_index} show the concrete behaviors of the target program missed in these near-complete runs. In every case, the agent wrote and ran its own unit tests to verify the correctness of the generated code, observed that all of its unit tests passed, and decided that the problem was considered~solved.

\begin{table}[ht]
\centering
\small
{\renewcommand{\textbf}[1]{{\bfseries #1}}\renewcommand{\arraystretch}{1.12}
\begin{tabular}{@{}p{0.17\linewidth}p{0.22\linewidth}p{0.53\linewidth}@{}}
\toprule
\textbf{Task} & \textbf{Configuration} & \textbf{What the submission leaves out} \\
\midrule
\texttt{alertmanager} (Go) & Claude Opus 5, Claude Code & One behavior in each of the three capabilities (e.g., how a delivery failed when comparing receipts) \\
\texttt{requests-cache} (Python) & Claude Opus 5, Claude Code & Passing active request settings to a custom cache-key function on the \texttt{contains} path \\
\texttt{transitions} (Python) & GPT 5.6 Sol, mini-swe-agent & Requiring two process identities that the specification keeps separate to be equal during recovery \\
\texttt{gix-diff} (Rust) & GPT 5.6 Sol, Codex & Aborting the underlying tree traversal when a user callback returns \texttt{Break} \\
\texttt{doit-runner} (Python) & Qwen 3.8 Max, Claude Code & Delaying a decorated task creator until after its prerequisite executes instead of running it at load time \\
\texttt{babel} (Python) & Kimi K3, Claude Code & Raising the specified \texttt{PoFileError} instead of crashing when a catalog entry lacks a translation \\
\bottomrule
\end{tabular}}
\caption{\textbf{Summary of the six case studies in this appendix.} Task names correspond to the released names in Table~\ref{tab:app_index}.}
\label{tab:app_case_index}
\end{table}

\subsection{Three Behaviors, Three Capabilities: \texttt{alertmanager}}
\label{app:case_alertmanager}

On the Go task \texttt{alertmanager}, the specification defines three capabilities in the dataset checked by 72 hidden test cases in the test suite.
On this task, the generated code from Claude Opus 5 with Claude Code passes 69 of the 72 test cases, a 95.8\% pass rate, yet fails to solve any~capability.

\textbf{The agent's last check.}
Across 121 tool calls, the agent runs the unit tests it wrote five times to check the correctness of the generated code, with the final test run occurring on its 119th tool call before~submission.

\begin{tcolorbox}[appfile, title={Tool call 119 of 121}]
\begin{Verbatim}
$ GOFLAGS=-mod=readonly GOPROXY=off go build ./... && GOPROXY=off go test -count=1 ./... 2>&1 \
    | tail -5 && echo ALL_OK
ok      github.com/prometheus/alertmanager/provider/mem   0.012s
ok      github.com/prometheus/alertmanager/receipt        0.020s
ok      github.com/prometheus/alertmanager/silence        0.016s
ok      github.com/prometheus/alertmanager/test           0.216s
ok      github.com/prometheus/alertmanager/types          0.002s
ALL_OK
\end{Verbatim}
\end{tcolorbox}

\looseness=-1
\textbf{What the hidden tests find.}
As shown in Table~\ref{tab:app_case}, each of the three failing test cases in the test suite checks a required behavior stated in the specification, with one failing test case in each of the three~capabilities.

\begin{table}[ht]
\centering
\small
{\renewcommand{\textbf}[1]{{\bfseries #1}}\renewcommand{\arraystretch}{1.2}
\begin{tabular}{@{}p{0.2\linewidth}p{0.4\linewidth}p{0.32\linewidth}@{}}
\toprule
\textbf{Failing hidden test} & \textbf{What the specification states} & \textbf{What the agent's tests check} \\
\midrule
Matcher round trip & A matcher formatted with \texttt{String} and parsed back with \texttt{ParseMatcher} matches the same value (Representative Workflows). & No self-test formats and reparses a matcher whose value requires escaping. \\
Receipt comparison & \texttt{Equivalent} and \texttt{Diff} report every semantic difference between two lifecycles (Validation and comparison). & Compares two receipts that differ in their receiver, but none that differ in a delivery error. \\
Group-key identity & A captured receipt reconciles the group keys of its route and group facts (Lifecycle capture). & No self-test captures a group whose key was not produced by any route. \\
\bottomrule
\end{tabular}}
\caption{\textbf{The three behaviors missed by the \texttt{alertmanager} submission.} Because each missed behavior belongs to a different capability, the run delivers 0 of 3~capabilities.}
\label{tab:app_case}
\end{table}

\textbf{The same reading on both sides.}
The model writes a unit test for receipt comparison to check the behavior of the generated code on a semantic difference, yet the only difference its test case constructs is a modified receiver name.
In our test set, the failing test case modifies only the error status of a delivery, and the source code for \texttt{Equivalent} in the generated code records only whether a delivery failed and not how it~failed.

\begin{tcolorbox}[appfile, title={receipt/receipt\_test.go (written by the agent, excerpt)}]
\begin{Verbatim}
routes3[0].Receiver = "ops"   // a semantic difference
c, err := Capture(fullPlan(t), routes3, groups, sups, api, j)
[...]
if a.Equivalent(c) {
    t.Error("receipts should not be equivalent")
}
\end{Verbatim}
\end{tcolorbox}

\begin{tcolorbox}[appfile, title={Hidden test (excerpt)}]
\begin{Verbatim}
before := mk("webhook rejected request (status:500)")
after := mk("webhook rejected request (status:503)")
if before.Equivalent(after) {
    t.Errorf("two lifecycles whose only difference is a delivery error status code [...]")
}
\end{Verbatim}
\end{tcolorbox}

Because the unit tests written by the model check the correctness of only the difference that the source code already tracks, the unit tests pass and miss the requirement in the~specification.

\subsection{One Call Path Out of Four: \texttt{requests-cache}}
\label{app:case_requests}

\textbf{Requirement.}
In \texttt{requests-cache}, the specification states that a custom \texttt{key\_fn} must replace default key generation for session lookup, backend storage, and \texttt{contains(request=...)} to define the desired behavior of the target program.
In addition, the function in the source code of the submission receives the prepared request together with the active public key settings such as \texttt{ignored\_parameters}, \texttt{content\_root\_key}, \texttt{match\_headers}, and \texttt{verify} (Matching and Redaction).
A cross-view invariant in the specification also requires the key used by \texttt{contains(request=...)} to match the key in the cache under which the generated code stores the output of the target~program.

\textbf{Submission.}
On this problem in the dataset, the generated code from Claude Opus 5 with Claude Code passes 9 of the 10 test cases in the matching capability.
In the source code of the submission, the send path passes the request keyword arguments to \texttt{create\_key(request, **kwargs)}, yet the \texttt{contains} method omits the \texttt{verify} parameter and calls \texttt{create\_key(request)} without keyword~arguments.

\begin{tcolorbox}[appfile, title={requests\_cache/backends/base.py (submitted, lines 131--143, excerpt)}]
\begin{Verbatim}
def contains(self, key: Optional[str] = None, request: AnyRequest = None,
             url: Optional[str] = None) -> bool:
    if key is not None:
        return key in self.responses or key in self.redirects
    if request is not None:
        return self.contains(self.create_key(request))
\end{Verbatim}
\end{tcolorbox}

Because the built-in key function defaults a missing \texttt{verify} argument to \texttt{True}, this error in the source code has no effect under default key generation and appears only when a user provides the custom key function to specify the desired behavior of the~cache.

\textbf{Distinguishing scenario.}
When a session uses a custom \texttt{key\_fn} that includes \texttt{verify} in the cache key, sending a \texttt{GET} request and then calling \texttt{contains} on that same input shows that the generated code fails to produce the same outputs as the reference solution in our test~set.

\begin{center}
\small
\begin{tabular}{@{}lll@{}}
\toprule
 & \textbf{Stored key} & \textbf{\texttt{contains(request=same GET)}} \\
\midrule
Specification (reference implementation) & \texttt{GET <url> verify=True} & \texttt{True} \\
Submission & \texttt{GET <url> verify=True} & \texttt{False} \\
\bottomrule
\end{tabular}
\end{center}

\textbf{Why the agent's tests passed.}
Although the model wrote a unit test to verify the correctness of this requirement in the specification by recording the keyword arguments passed to each call of the custom key function, its assertion checks only the first recorded call (\texttt{seen[0]}).

\begin{tcolorbox}[appfile, title={tests/test\_matching.py (written by the agent, lines 122--125)}]
\begin{Verbatim}
kwargs = seen[0]
for name in ('ignored_parameters', 'content_root_key', 'match_headers', 'serializer', 'verify'):
    assert name in kwargs
assert kwargs['ignored_parameters'] == ['api_key']
\end{Verbatim}
\end{tcolorbox}

In this test case, \texttt{seen[0]} comes from the send path, and the \texttt{contains} call is recorded in \texttt{seen[1]} without \texttt{verify}.
Because the mock key function in the unit test written by the model also ignores \texttt{verify} when computing its output, the submission passes all 87 of its unit tests. Both the source code and the unit tests check the correctness of only the first of the four call paths stated in the~specification.

\subsection{An Identity the Specification Does Not Impose: \texttt{transitions}}
\label{app:case_transitions}

\textbf{Requirement.}
To specify the desired behavior of the target program on the \texttt{transitions} task in our dataset, the specification states that \texttt{recover(prepare\_id, delivery\_id, *, now, worker)} completes a prepared transition only after a later process in the system acquires the expired scheduler lease and current attachment ownership.
To define the desired behavior of the software, the specification states that the function commits at most one revision and acknowledges the same journal receipt while staging one publication (Representative Workflows).
In the declared public interface, attachment ownership is transferred using a separate identifier in \texttt{claim\_owner(model\_id, process\_id)}, and the desired behavior of the target program never requires the \texttt{worker} name in the source code to equal the owner \texttt{process\_id}.

\textbf{Submission.}
On this problem in the dataset, GPT 5.6 Sol with \texttt{mini-swe-agent} passes 83 of the 84 test cases in the test suite and 13 of the 14 test cases in the recovery capability.
The submission fails a single test case because its source code for \texttt{recover} adds an unstated check requiring the \texttt{worker} name to match the attachment's~\texttt{process\_id}.

\begin{tcolorbox}[appfile, title={transitions/\_\_init\_\_.py (submitted, lines 856--859)}]
\begin{Verbatim}
if not attachment or not attachment.get("attached"):
    raise DetachedModelError(prep["entity_id"])
if attachment.get("process_id") != worker:
    raise GenerationConflict("recovery worker does not own the attachment")
\end{Verbatim}
\end{tcolorbox}

\textbf{Distinguishing scenario.}
In our test set, a worker named \texttt{crashed} claims a delivery and prepares a transition, attachment ownership is transferred to process \texttt{recovery-process}, and after lease expiration a worker named \texttt{recovery} reclaims the delivery and calls \texttt{recover}.
On this input, the generated code raises an error, and the reference solution passes the test case by completing the~transition.

\begin{center}
\small
\begin{tabular}{@{}lllll@{}}
\toprule
 & \textbf{\texttt{recover}} & \textbf{Revisions} & \textbf{Delivery} & \textbf{State} \\
\midrule
Specification (reference implementation) & returns & 1 & acknowledged & \texttt{complete} \\
Submission & \texttt{GenerationConflict} & 0 & claimed & \texttt{pending} \\
\bottomrule
\end{tabular}
\end{center}

Changing the worker name to \texttt{recovery-process} without modifying any other part of the input causes the generated code to produce the correct output for a given input, confirming that this extra check in the source code is the cause of the error in our test~set.

\textbf{Why the agent's tests passed.}
In the only unit test written by the model for this capability in the dataset, the test script passes the same string (\texttt{'new'}) for both the scheduler worker name and the attachment owner ID, so the unit test in the test suite passes despite the unstated check in the generated~code.

\begin{tcolorbox}[appfile, title={Agent's recovery check (transcript, excerpt)}]
\begin{Verbatim}
second = s.claim('new', now=2, lease_seconds=5)
a.claim_owner('e', 'new', expected_attachment_generation=1)
out = dm.recover(prep['prepare_id'], dl['delivery_id'], now=2, worker='new')
\end{Verbatim}
\end{tcolorbox}

Because the model introduced this extra assumption in the generated code from the same reading of the specification and used the same assumption when writing its unit tests, the unit tests could not check the correctness of recovery before~submission.

\subsection{A Break That Does Not Cancel: \texttt{gix-diff}}
\label{app:case_gix}

\textbf{Requirement.}
For tree diffing with rewrite detection in \texttt{gix-diff}, the specification states that when no rewrite tracker is enabled, ``the change is converted and handed to the callback immediately'' and ``every \texttt{visit} result is checked immediately''.
\looseness=-1
It also states that ``a \texttt{Break} aborts the traversal with the cancelled error'' and ``a cancellation with no stored error is instead reported as a diff error carrying the~cancellation''.

\textbf{Submission.}
On this capability in the dataset, the generated code from GPT 5.6 Sol with Codex passes 8 of the 11 test cases in the test suite. In the source code of the submission, however, the implementation of \texttt{tree\_with\_rewrites} fails to produce the correct output because it traverses both trees to completion using an internal recorder that never aborts, and then replays the recorded changes to the user~callback.

\begin{tcolorbox}[appfile, title={src/tree\_with\_rewrites.rs (submitted, lines 31--32, reformatted)}]
\begin{Verbatim}
let mut recorder = crate::tree::Recorder::default().track_location(options.location);
crate::tree(lhs, rhs, tree_diff_state, objects, &mut recorder)?;
[...]
for r in &recorder.records {
    let (c, p) = record_fields(r);
    match for_each(plain(&c, p)).map_err(|e| Error::ForEach(e.into()))? {
        std::ops::ControlFlow::Continue(()) => {},
        std::ops::ControlFlow::Break(()) => break,
    }
}
Ok(None)
\end{Verbatim}
\end{tcolorbox}

Because the tree traversal has already finished before the user callback is called for the first time, returning \texttt{Break} from the callback only exits the replay loop and causes the generated code to return \texttt{Ok(None)} instead of the required cancellation~error.

\textbf{Distinguishing scenarios.}
To evaluate the correctness of the generated code, we compare the reference solution and the submission on two test cases in the test suite where the user callback returns \texttt{Break} on the first~change.

\begin{center}
\small
\begin{tabular}{@{}p{0.34\linewidth}p{0.29\linewidth}p{0.29\linewidth}@{}}
\toprule
\textbf{Scenario} & \textbf{Specification (reference)} & \textbf{Submission} \\
\midrule
Empty tree against blobs \texttt{a}, \texttt{b} & \texttt{Err(Diff(Cancelled))}, callback saw \texttt{a} & \texttt{Ok(None)}, callback saw \texttt{a} \\
Empty tree against blob \texttt{a} and a subtree whose object is missing & \texttt{Err(Diff(Cancelled))}, callback saw \texttt{a} & \texttt{Err(Diff(Find(..)))}, no callback \\
\bottomrule
\end{tabular}
\end{center}

The second test case in the test suite directly shows the effect of buffering in the source code: because the generated code reads the entire tree before calling the callback once, it fails to produce the correct output on a missing subtree object that a streaming traversal aborted on \texttt{a} never~visits.

\textbf{Why the agent's tests passed.}
Across the seven unit tests written by the model, none calls \texttt{tree\_with\_rewrites} or checks the behavior of the target program when returning \texttt{Break} from a callback.
The submission passes all test cases in its own test set after implementing the wrapper in the source code by buffering records, without running unit tests to verify the early-abort requirement in the~specification.

\subsection{A Known Limitation Left Out of the Report: \texttt{doit-runner}}
\label{app:case_doit}

\textbf{Requirement.}
In \texttt{doit-runner}, the specification defines \texttt{create\_after} as a decorator to specify the desired behavior of delayed task creation, requiring it to ``delay task creation until named tasks have executed'', where \texttt{executed} names the prerequisite task and \texttt{creates} names the tasks that the delayed creator will~produce.

\textbf{Submission.}
On this problem in the dataset, the generated code from Qwen 3.8 Max with Claude Code passes 4 of the 6 unit tests in the test suite for the scheduling capability and fails the two test cases that check \texttt{create\_after}. In the source code of the submission, the task factory appends a decorated creator to \texttt{self.delayed}, yet it still calls the creator in the generated code during task~loading.

\begin{tcolorbox}[appfile, title={doit/taskgen.py (submitted, lines 141--164, excerpt)}]
\begin{Verbatim}
executed = getattr(creator, "create_after", None)
if executed:
    self.delayed.append((name, obj))
[...]
try:
    returned = creator()
[...]
if inspect.isgenerator(returned):
    self._process_subtasks(basename, returned, extra_params,
\end{Verbatim}
\end{tcolorbox}

\looseness=-1
Because no other part of the generated code in the submission reads \texttt{self.delayed} or registers \texttt{executed} as a task dependency, any delayed creator is executed at load time before its prerequisite task has~run.

\textbf{Distinguishing scenario.}
In our test set, a prerequisite task \texttt{setup} writes a manifest file and a creator decorated with \texttt{create\_after(executed='setup', creates=['later'])} reads that manifest to generate subtasks, where the reference solution passes all test cases and the generated code fails at load~time.

\begin{center}
\small
\begin{tabular}{@{}lp{0.62\linewidth}@{}}
\toprule
 & \textbf{Outcome} \\
\midrule
Specification (reference) & Runs \texttt{setup}, then \texttt{later:a} and \texttt{later:b}, exit 0 \\
Submission & \texttt{FileNotFoundError} for the manifest while the task list is loaded, exit 3, nothing runs \\
\bottomrule
\end{tabular}
\end{center}

\textbf{Why the agent's tests passed.}
Among the 90 unit tests written by the model to check the correctness of the generated code, the only unit test in the test set that calls \texttt{create\_after} checks that the decorator sets two attributes on the function in the source code without running any~tasks.

\begin{tcolorbox}[appfile, title={tests/test\_doit.py (written by the agent, lines 1239--1245, excerpt)}]
\begin{Verbatim}
assert task_delayed.create_after == ["setup"]
assert task_delayed.creates == ["x"]
\end{Verbatim}
\end{tcolorbox}

In this run on the benchmark, the model noticed the omission while generating the source code, recording in the transcript that ``if created eagerly, those files might not exist yet. But for a basic test, eager creation is fine. Let me leave it''.
Once the submission passed all 90 of the unit tests in its own test set, the model decided that the problem was considered solved and verified without checking the correctness of that delayed~creation.

\subsection{One Kind of Invalid Input Out of Two: \texttt{babel}}
\label{app:case_babel}

\textbf{Requirement.}
On the \texttt{babel} problem in the dataset, the specification states that \texttt{read\_po()} accepts a text file or line iterator to construct a \texttt{Catalog}, and that when \texttt{abort\_invalid} is enabled on structurally invalid PO input, the generated code must raise \texttt{PoFileError}.
\looseness=-1
To satisfy the desired behavior of the target program on invalid PO files, the submission must return a catalog when the flag is false and raise \texttt{PoFileError} when~enabled.

\textbf{Submission.}
On this problem in the dataset, the generated code from Kimi K3 with Claude Code passes 6 of the 7 unit tests in the test suite for the PO-reading capability.
The submission fails because when a catalog entry ends, its parser in the source code assumes that at least one translation line (\texttt{msgstr}) was seen and indexes directly into \texttt{self.translations[0]}.

\begin{tcolorbox}[appfile, title={babel/messages/pofile.py (submitted, lines 197--210, excerpt)}]
\begin{Verbatim}
if isinstance(msgid, tuple):
    string = [''] * self.catalog.num_plurals
    [...]
else:
    string = self.translations[0][1].denormalize()
\end{Verbatim}
\end{tcolorbox}

Because no source code in the submission checks the correctness of the input when an entry has a \texttt{msgid} without a \texttt{msgstr}, the generated code fails to produce the correct error and crashes with an \texttt{IndexError} instead of raising~\texttt{PoFileError}.

\textbf{Distinguishing scenario.}
To verify the correctness of the output, we test the generated code on a single-entry PO input containing a \texttt{msgid} line with no \texttt{msgstr} line under both settings of~\texttt{abort\_invalid}.

\begin{center}
\small
\begin{tabular}{@{}p{0.42\linewidth}p{0.5\linewidth}@{}}
\toprule
\textbf{Call} & \textbf{Outcome} \\
\midrule
\multicolumn{2}{@{}l}{\texttt{read\_po(StringIO('msgid "missing translation"\textbackslash n'), abort\_invalid=True)}} \\
\quad Specification (reference) & \texttt{PoFileError: missing msgstr for msgid 'missing translation'} \\
\quad Submission & \texttt{IndexError: list index out of range} \\
\multicolumn{2}{@{}l}{The same input with \texttt{abort\_invalid=False}} \\
\quad Specification (reference) & Returns a catalog and prints a warning \\
\quad Submission & \texttt{IndexError: list index out of range} \\
\bottomrule
\end{tabular}
\end{center}

\textbf{Why the agent's tests passed.}
The only unit test written by the model to check the behavior of the generated code on \texttt{abort\_invalid} tests the opposite structural error: a \texttt{msgstr} line that has no preceding \texttt{msgid}~line.

\begin{tcolorbox}[appfile, title={tests/test\_pofile.py (written by the agent, lines 105--110)}]
\begin{Verbatim}
def test_abort_invalid(self):
    buf = StringIO('msgstr "unmatched"\n')
    with pytest.raises(PoFileError):
        read_po(buf, abort_invalid=True)
    # without abort_invalid, no exception
    read_po(StringIO('msgstr "unmatched"\n'))
\end{Verbatim}
\end{tcolorbox}

Although the model noted during its initial planning turn that an entry with ``msgid without msgstr'' is invalid and should raise an error when that flag is set, it never wrote source code or a unit test to check the correctness of that input.
After passing the unit tests in its own test set across all 155 test cases, the model decided that the problem was considered solved and~verified.

\subsection{What the Cases Show}
\label{app:case_summary}

The results in Table~\ref{tab:app_case_checks} compare the unit test executed by the model in each of the six runs against a test case in the test suite that separates the behavior of the generated code from the reference solution.
Across all six runs on the benchmark, the unit tests written by the model call the declared public interface and pass on both the submission and the reference solution, so they cannot check the correctness of the missed~behavior.

\begin{table}[ht]
\centering
\small
{\renewcommand{\textbf}[1]{{\bfseries #1}}\renewcommand{\arraystretch}{1.15}
\begin{tabular}{@{}p{0.14\linewidth}p{0.24\linewidth}p{0.265\linewidth}p{0.265\linewidth}@{}}
\toprule
\textbf{Task} & \textbf{Requirement} & \textbf{The agent's check} & \textbf{A check that separates them} \\
\midrule
\texttt{alertmanager} & Comparison reports every semantic difference & Receipts differing in their receiver & Receipts differing only in a delivery's error \\
\texttt{requests-cache} & One key function on all four call paths & Arguments of the first call & Arguments of every call, including \texttt{contains} \\
\texttt{transitions} & Recovery by a later process & One name as both worker and owner & Different names for worker and owner \\
\texttt{gix-diff} & A breaking callback cancels the traversal & None for the wrapper & A callback that breaks on its first change \\
\texttt{doit-runner} & Creation after the prerequisite executes & The decorator's attributes & A creator that reads the prerequisite's file \\
\texttt{babel} & Invalid input raises \texttt{PoFileError} & A translation without an id & An id without a translation \\
\bottomrule
\end{tabular}}
\caption{\textbf{Comparison of the agents' own checks with checks that separate the submitted behavior from the specification.} In every case, the agent's check passes on both the submission and the reference~implementation.}
\label{tab:app_case_checks}
\end{table}

Across these six case studies in our dataset, we observe that models fail in three common ways when generating code for a repository.
First, we find that each missed behavior is stated in the specification, yet lies off the main execution path in the source code of the target program, such as a secondary call path or an early-termination callback.
Second, because the unit tests written by the model come from the same reading of the specification as the generated code, they check the behavior of the generated code only on the cases that the source code handles.
This holds even on tasks such as \texttt{requests-cache} and \texttt{alertmanager} where the model writes unit tests to check the requirement that fails.
\looseness=-1
Third, we find that models rely on passing the unit tests they wrote to decide that the problem is considered solved, submitting the generated code even when they noted the missing case earlier, which shows why measuring model performance on the benchmark using FCR is essential.

\section{Task Index}
\label{app:index}

The full list of all 150 tasks in our dataset is shown in Table~\ref{tab:app_index}, grouped by programming~language.

{\footnotesize\renewcommand{\textbf}[1]{{\bfseries #1}}\renewcommand{\arraystretch}{1.0}
\setlength{\tabcolsep}{5pt}
\newcommand{\taskIndexCaption}{\textbf{Index of all 150 Spec2Repo tasks.} For each task, we list its released name and application domain, the number of hidden tests and specified capabilities, the mean FCR (\%) across all twelve configurations, and the number of configurations that resolve the task.}
\ifdefined\XeTeXversion
\begin{longtable}{@{}llrrrr@{}}
\caption{\taskIndexCaption}\label{tab:app_index}\\
\toprule
\textbf{Task} & \textbf{Domain} & \textbf{Tests} & \textbf{Capab.} & \textbf{Mean FCR} & \textbf{Resolved} \\
\midrule
\endfirsthead
\toprule
\textbf{Task} & \textbf{Domain} & \textbf{Tests} & \textbf{Capab.} & \textbf{Mean FCR} & \textbf{Resolved} \\
\midrule
\endhead
\bottomrule
\endfoot
\else
\begin{table}
\caption{\taskIndexCaption}\label{tab:app_index}
\begin{tabular}{@{}llrrrr@{}}
\toprule
\textbf{Task} & \textbf{Domain} & \textbf{Tests} & \textbf{Capab.} & \textbf{Mean FCR} & \textbf{Resolved} \\
\midrule
\fi
\multicolumn{6}{@{}l}{\cellcolor{SRLavender}\textit{\textbf{Python} (67 tasks)}} \\*
\texttt{agate} & Data \& schemas & 112 & 16 & 60.4 & -- \\
\texttt{anyio} & Networking \& services & 128 & 27 & 67.6 & -- \\
\texttt{apscheduler-jobs} & Workflows \& state & 136 & 13 & 50.0 & -- \\
\texttt{apscheduler-recovery} & Workflows \& state & 93 & 8 & 66.7 & -- \\
\texttt{asciimatics} & Documents \& text & 75 & 22 & 57.6 & -- \\
\texttt{authlib} & Networking \& services & 68 & 8 & 66.7 & 4 \\
\texttt{babel} & Documents \& text & 137 & 18 & 49.1 & -- \\
\texttt{bandit} & Developer tooling & 153 & 20 & 66.7 & -- \\
\texttt{beancount} & Data \& schemas & 85 & 13 & 55.8 & -- \\
\texttt{boltons} & Data \& schemas & 197 & 28 & 79.8 & -- \\
\texttt{cattrs} & Data \& schemas & 108 & 14 & 63.1 & -- \\
\texttt{cerberus} & Data \& schemas & 102 & 12 & 47.2 & -- \\
\texttt{click} & Developer tooling & 85 & 12 & 61.8 & -- \\
\texttt{cookiecutter} & Developer tooling & 99 & 17 & 49.5 & -- \\
\texttt{copier} & Developer tooling & 71 & 12 & 50.0 & -- \\
\texttt{dateparser} & Documents \& text & 67 & 9 & 59.3 & -- \\
\texttt{dateutil} & Documents \& text & 81 & 5 & 68.3 & 1 \\
\texttt{deal} & Developer tooling & 133 & 15 & 53.3 & -- \\
\texttt{diskcache} & Storage \& caching & 140 & 20 & 70.0 & 1 \\
\texttt{dnspython} & Networking \& services & 114 & 19 & 51.3 & 1 \\
\texttt{dogpile-cache} & Storage \& caching & 90 & 17 & 66.7 & 1 \\
\texttt{doit-runner} & Developer tooling & 101 & 17 & 55.9 & -- \\
\texttt{doit-workflow} & Developer tooling & 71 & 13 & 51.3 & -- \\
\texttt{dynaconf} & Configuration & 127 & 20 & 51.2 & -- \\
\texttt{ezdxf} & Documents \& text & 88 & 18 & 80.6 & 4 \\
\texttt{fire} & Developer tooling & 68 & 9 & 32.4 & -- \\
\texttt{flit} & Developer tooling & 65 & 10 & 92.5 & 7 \\
\texttt{fonttools} & Documents \& text & 69 & 14 & 73.8 & -- \\
\texttt{fpdf2} & Documents \& text & 77 & 13 & 80.1 & 1 \\
\texttt{fsspec} & Storage \& caching & 103 & 12 & 72.9 & 1 \\
\texttt{glom} & Data \& schemas & 88 & 18 & 74.5 & -- \\
\texttt{gunicorn} & Networking \& services & 97 & 21 & 61.5 & -- \\
\texttt{h2} & Networking \& services & 150 & 15 & 53.9 & -- \\
\texttt{httpcore} & Networking \& services & 107 & 14 & 43.5 & -- \\
\texttt{hy} & Languages \& parsing & 76 & 9 & 56.5 & -- \\
\texttt{hypercorn} & Networking \& services & 78 & 12 & 65.3 & 1 \\
\texttt{jedi} & Languages \& parsing & 86 & 19 & 67.1 & -- \\
\texttt{jrnl} & Documents \& text & 169 & 23 & 70.3 & -- \\
\texttt{jupyter-client} & Networking \& services & 65 & 9 & 40.7 & -- \\
\texttt{lektor} & Documents \& text & 83 & 16 & 52.6 & -- \\
\texttt{litestar} & Networking \& services & 74 & 11 & 73.5 & -- \\
\texttt{loguru} & Developer tooling & 73 & 13 & 73.1 & 1 \\
\texttt{luigi} & Workflows \& state & 81 & 11 & 67.4 & -- \\
\texttt{marshmallow} & Data \& schemas & 152 & 18 & 70.4 & -- \\
\texttt{nbconvert} & Documents \& text & 76 & 21 & 78.6 & -- \\
\texttt{nikola} & Documents \& text & 74 & 22 & 76.1 & -- \\
\texttt{oslo-config} & Configuration & 72 & 7 & 69.0 & 1 \\
\texttt{parso} & Languages \& parsing & 75 & 9 & 30.6 & -- \\
\texttt{peewee} & Storage \& caching & 98 & 24 & 58.3 & -- \\
\texttt{pelican} & Documents \& text & 87 & 13 & 74.4 & 2 \\
\texttt{pint} & Data \& schemas & 115 & 13 & 39.7 & -- \\
\texttt{poethepoet} & Developer tooling & 87 & 17 & 63.2 & -- \\
\texttt{pony} & Storage \& caching & 82 & 9 & 64.8 & -- \\
\texttt{pre-commit} & Developer tooling & 122 & 14 & 83.9 & 2 \\
\texttt{prompt-toolkit} & Documents \& text & 132 & 24 & 66.3 & -- \\
\texttt{quart-workflow} & Networking \& services & 68 & 7 & 51.2 & -- \\
\texttt{requests-cache} & Networking \& services & 114 & 17 & 71.6 & -- \\
\texttt{rq} & Workflows \& state & 89 & 19 & 61.0 & -- \\
\texttt{schematics} & Data \& schemas & 127 & 22 & 69.3 & -- \\
\texttt{starlette} & Networking \& services & 178 & 23 & 71.0 & -- \\
\texttt{statemachine} & Workflows \& state & 73 & 12 & 50.7 & -- \\
\texttt{structlog} & Developer tooling & 100 & 23 & 87.3 & 2 \\
\texttt{textx} & Languages \& parsing & 63 & 11 & 59.8 & -- \\
\texttt{tox} & Developer tooling & 82 & 18 & 60.2 & -- \\
\texttt{transitions} & Workflows \& state & 84 & 7 & 63.1 & -- \\
\texttt{vcrpy} & Networking \& services & 71 & 7 & 31.0 & -- \\
\texttt{xmlschema} & Data \& schemas & 88 & 10 & 58.3 & 1 \\
\multicolumn{6}{@{}l}{\cellcolor{SRLavender}\textit{\textbf{TypeScript} (28 tasks)}} \\*
\texttt{avsc} & Data \& schemas & 169 & 13 & 53.8 & -- \\
\texttt{casbin} & Networking \& services & 161 & 9 & 50.0 & -- \\
\texttt{chevrotain} & Languages \& parsing & 114 & 11 & 62.1 & -- \\
\texttt{compile-cache} & Developer tooling & 89 & 12 & 60.4 & -- \\
\texttt{config-overlay} & Configuration & 95 & 10 & 53.3 & -- \\
\texttt{dependency-cruiser-rules} & Developer tooling & 128 & 5 & 23.3 & 1 \\
\texttt{dependency-cruiser-violations} & Developer tooling & 69 & 10 & 47.5 & -- \\
\texttt{event-log} & Storage \& caching & 98 & 9 & 61.1 & -- \\
\texttt{fair-scheduler} & Workflows \& state & 97 & 8 & 18.8 & -- \\
\texttt{file-snapshot} & Storage \& caching & 96 & 11 & 59.1 & -- \\
\texttt{geo-replica} & Storage \& caching & 97 & 11 & 60.6 & -- \\
\texttt{graphql-inspector-core} & Developer tooling & 139 & 12 & 64.6 & -- \\
\texttt{immer} & Workflows \& state & 193 & 11 & 65.2 & 2 \\
\texttt{index-maintainer} & Storage \& caching & 88 & 8 & 58.3 & -- \\
\texttt{joi} & Data \& schemas & 260 & 21 & 56.3 & -- \\
\texttt{jsonata} & Languages \& parsing & 128 & 14 & 48.2 & -- \\
\texttt{memfs} & Storage \& caching & 159 & 16 & 53.6 & -- \\
\texttt{mobx} & Workflows \& state & 139 & 20 & 81.7 & -- \\
\texttt{postcss} & Languages \& parsing & 138 & 14 & 32.1 & -- \\
\texttt{prosemirror-model} & Documents \& text & 175 & 13 & 64.7 & -- \\
\texttt{proto-framer} & Networking \& services & 102 & 9 & 52.8 & -- \\
\texttt{query-engine} & Storage \& caching & 88 & 9 & 72.2 & -- \\
\texttt{rrule} & Workflows \& state & 233 & 7 & 41.7 & -- \\
\texttt{saga-coordinator} & Workflows \& state & 89 & 9 & 70.4 & -- \\
\texttt{tanstack-table-core} & Data \& schemas & 291 & 19 & 64.5 & -- \\
\texttt{xstate-engine} & Workflows \& state & 173 & 17 & 57.4 & -- \\
\texttt{xstate-transition} & Workflows \& state & 155 & 11 & 53.8 & -- \\
\texttt{yjs} & Workflows \& state & 170 & 12 & 68.8 & 2 \\
\multicolumn{6}{@{}l}{\cellcolor{SRLavender}\textit{\textbf{Rust} (24 tasks)}} \\*
\texttt{cargo-generate} & Developer tooling & 133 & 18 & 60.2 & -- \\
\texttt{config} & Configuration & 90 & 5 & 86.7 & 6 \\
\texttt{egglog} & Languages \& parsing & 127 & 17 & 12.7 & -- \\
\texttt{evalexpr} & Languages \& parsing & 68 & 12 & 41.7 & -- \\
\texttt{fluent-syntax} & Languages \& parsing & 110 & 8 & 38.5 & -- \\
\texttt{gix-commitgraph} & Version control \& artifacts & 87 & 9 & 71.3 & -- \\
\texttt{gix-config} & Version control \& artifacts & 127 & 12 & 39.6 & -- \\
\texttt{gix-diff} & Version control \& artifacts & 141 & 9 & 45.4 & -- \\
\texttt{gix-dir} & Version control \& artifacts & 82 & 8 & 76.0 & 2 \\
\texttt{gix-merge} & Version control \& artifacts & 128 & 13 & 62.2 & -- \\
\texttt{gix-odb} & Version control \& artifacts & 79 & 19 & 96.1 & 9 \\
\texttt{gix-pack} & Version control \& artifacts & 82 & 16 & 40.6 & -- \\
\texttt{gix-pathspec} & Version control \& artifacts & 131 & 10 & 95.8 & 8 \\
\texttt{gix-ref} & Version control \& artifacts & 87 & 11 & 70.5 & -- \\
\texttt{gix-status} & Version control \& artifacts & 71 & 7 & 56.0 & -- \\
\texttt{governor} & Networking \& services & 90 & 7 & 95.2 & 9 \\
\texttt{guppy} & Developer tooling & 155 & 17 & 10.3 & -- \\
\texttt{lsm-tree} & Storage \& caching & 322 & 16 & 61.5 & -- \\
\texttt{native-db} & Storage \& caching & 255 & 17 & 44.1 & -- \\
\texttt{pest-meta} & Languages \& parsing & 101 & 9 & 90.7 & 6 \\
\texttt{pubgrub} & Developer tooling & 86 & 9 & 40.7 & -- \\
\texttt{rhai} & Languages \& parsing & 116 & 14 & 40.5 & -- \\
\texttt{textwrap} & Documents \& text & 124 & 18 & 72.2 & -- \\
\texttt{toml} & Languages \& parsing & 195 & 8 & 6.2 & -- \\
\multicolumn{6}{@{}l}{\cellcolor{SRLavender}\textit{\textbf{Java} (17 tasks)}} \\*
\texttt{archunit} & Developer tooling & 84 & 15 & 55.0 & -- \\
\texttt{cache2k-core} & Storage \& caching & 96 & 14 & 76.8 & -- \\
\texttt{commons-configuration2} & Configuration & 85 & 14 & 48.8 & -- \\
\texttt{commons-jxpath} & Languages \& parsing & 138 & 19 & 73.7 & -- \\
\texttt{cron-utils} & Workflows \& state & 113 & 13 & 46.8 & -- \\
\texttt{indriya} & Data \& schemas & 114 & 9 & 66.7 & -- \\
\texttt{japicmp} & Developer tooling & 97 & 12 & 40.3 & -- \\
\texttt{javapoet} & Languages \& parsing & 124 & 18 & 74.1 & -- \\
\texttt{jpeek} & Developer tooling & 114 & 10 & 40.0 & 1 \\
\texttt{jsoup} & Documents \& text & 142 & 12 & 43.1 & -- \\
\texttt{mybatis-migrations} & Storage \& caching & 102 & 17 & 57.8 & -- \\
\texttt{pf4j} & Developer tooling & 108 & 14 & 66.7 & -- \\
\texttt{plumbline-core} & Developer tooling & 134 & 9 & 68.5 & -- \\
\texttt{sisu-inject} & Developer tooling & 119 & 16 & 58.9 & -- \\
\texttt{threeten-extra} & Documents \& text & 222 & 10 & 77.5 & 2 \\
\texttt{tinylog} & Developer tooling & 98 & 13 & 71.2 & -- \\
\texttt{univocity-parsers} & Data \& schemas & 182 & 10 & 48.3 & -- \\
\multicolumn{6}{@{}l}{\cellcolor{SRLavender}\textit{\textbf{Go} (14 tasks)}} \\*
\texttt{alertmanager} & Networking \& services & 72 & 3 & 41.7 & -- \\
\texttt{ent} & Languages \& parsing & 69 & 6 & 62.5 & -- \\
\texttt{eventhorizon} & Workflows \& state & 63 & 5 & 75.0 & 4 \\
\texttt{fx} & Developer tooling & 91 & 14 & 53.0 & -- \\
\texttt{go-containerregistry} & Version control \& artifacts & 67 & 2 & 29.2 & 3 \\
\texttt{go-git} & Version control \& artifacts & 68 & 5 & 75.0 & 2 \\
\texttt{go-workflows} & Workflows \& state & 79 & 14 & 47.0 & -- \\
\texttt{koanf} & Configuration & 91 & 11 & 77.3 & 3 \\
\texttt{kustomize} & Configuration & 67 & 9 & 67.6 & -- \\
\texttt{oras-go} & Version control \& artifacts & 79 & 17 & 56.4 & -- \\
\texttt{serf} & Networking \& services & 69 & 6 & 59.7 & 1 \\
\texttt{sh} & Languages \& parsing & 68 & 3 & 11.1 & -- \\
\texttt{task} & Developer tooling & 69 & 10 & 25.0 & -- \\
\texttt{templ} & Languages \& parsing & 74 & 3 & 33.3 & -- \\
\ifdefined\XeTeXversion
\end{longtable}
\else
\bottomrule
\end{tabular}
\end{table}
\fi}

\end{document}